\documentclass[pdflatex,sn-mathphys-num]{sn-jnl}

\usepackage[utf8]{inputenc}     % utf8 support; stops biber complaining about non-ascii characters
\usepackage{hyperref}
\usepackage{bm}         % bold math
\usepackage{slashed}    % for \slashed{}
\usepackage{graphicx}   % figures
\usepackage{cancel}     % cancel

\usepackage{multirow}
\usepackage{amsmath,amssymb,amsfonts}
\usepackage{amsthm}
\usepackage{mathrsfs}
\usepackage[title]{appendix}
\usepackage{textcomp}
\usepackage{manyfoot}
\usepackage{booktabs}
\usepackage{algorithm}
\usepackage{algorithmicx}
\usepackage{algpseudocode}
\usepackage{listings}

\usepackage{xcolor}
\definecolor{darkgreen}{hsb}{.333,1,.5}
\definecolor{darkblue}{hsb}{.667,1,.75}
\usepackage{hyperref}
\hypersetup{colorlinks=true,
        linkcolor=darkblue,
        linktoc=all,
        citecolor=darkgreen,
        urlcolor=darkblue}
\usepackage{url}

\DeclareMathOperator{\wedgie}{\wedge}

\DeclareMathOperator{\Sym}{Sym}

\DeclareMathOperator{\Tr}{Tr}

\begin{document} 

\title{Clifford(11,1) String Theory II: Strings}

\author*[1]{\fnm{Andrew J.\ S.} \sur{Hamilton}}\email{Andrew.Hamilton@colorado.edu}
\affil*[1]{\orgdiv{JILA and Dept.\ Astrophysical \& Planetary Sciences}, \orgname{U. Colorado Boulder}, \orgaddress{\street{Box 440}, \city{Boulder}, \postcode{80309}, \state{CO}, \country{USA}}}

\author[2]{\fnm{Tyler} \sur{McMaken}}\email{tcmcmaken@umary.edu}
\affil[2]{\orgdiv{Dept.\ of Mathematics and Physics}, \orgname{University of Mary}, \orgaddress{\street{7500 University Drive}, \city{Bismarck}, \postcode{58504}, \state{ND}, \country{USA}}}

\abstract{
\unboldmath
This paper continues the exploration of a tachyonic, bosonic string theory
%Clifford(11,1) string theory,
in which fermions are not strings,
but rather occupy a curved D-brane boundary of open strings,
and the open-string tachyon supplies the Higgs sector.
The fermionic D-brane occupies the 11+1 dimensions of the Clifford algebra
$\textrm{Cl}(11,1)$,
while open strings fill out the additional 14 dimensions
of a maximal torus of the rank~14 subgroup
$\textrm{SU}(8)_R \times \textrm{SU}(8)_L$
of the group $G^2(10) = \textrm{U}(16)$ generated by multivectors
of grade 2~(mod~4) in $\textrm{Cl}(10)$,
for a total of $12{+}14 = 26$ dimensions.
An important result is that
there exist open-string solutions whose D-brane boundary is curved,
but those solutions are purely holomorphic (right-moving)
or purely antiholomorphic (left-moving)
without an associated closed string solution.
The only closed-string modes are completely neutral under all internal
gauge transformations;
for massless modes, these comprise just 4 modes,
the spin~$\pm 2$ graviton, and two spin~0 modes,
the scalar dilaton and the pseudoscalar 2-form.
}


		% Unified field theories and models

%\date{\today}

\maketitle

\newcommand{\ee}{e}	% exponential
\newcommand{\ii}{\iota}
\newcommand{\im}{i}	% imaginary
\newcommand{\transpose}{\top}

\newcommand{\fback}{\mkern-1.8mu f}	% f backspaced
\newcommand{\pback}{\mkern-1.5mu}	% backspace after prime
\newcommand{\mback}{\mkern-10mu}	% backspace before -

\newcommand{\dd}{d}			% differential
\newcommand{\dext}{\textrm{d}}		% exterior derivative
\newcommand{\DD}{D}			% covariant derivative
\newcommand{\bDD}{\bm{\DD}}
\newcommand{\ddi}[1]{\dd^{#1}\mkern-1.5mu}	% i-volume element
\newcommand{\Dext}{\textrm{D}}		% exterior derivative

\newcommand{\binomial}[2]{\bigl(\!\begin{smallmatrix}#1\\#2\end{smallmatrix}\!\bigr)}

\newcommand{\conj}[1]{\bar{#1}}		% C-conjugate of spinor
\newcommand{\reverse}[1]{\tilde{#1}}	% reverse of multivector or spinor
\newcommand\longconj[1]{\ThisStyle{%
  \setbox0=\hbox{$\SavedStyle#1$}%
  \stackengine{1.3\LMpt}{$\SavedStyle#1$}{\rule{\dimexpr\wd0-2\LMpt\relax}{.3\LMpt}}{O}{c}{F}{t}{S}%
}}

\newcommand{\upTup}{{\upT}{\uparrow}}
\newcommand{\upTdown}{{\upT}{\downarrow}}
\newcommand{\downTup}{{\downT}{\uparrow}}
\newcommand{\downTdown}{{\downT}{\downarrow}}
\newcommand{\Upup}{{{\Uparrow}{\uparrow}}}
\newcommand{\Downdown}{{{\Downarrow}{\downarrow}}}
\newcommand{\Downup}{{{\Downarrow}{\uparrow}}}
\newcommand{\Updown}{{{\Uparrow}{\downarrow}}}
\newcommand{\upup}{{{\uparrow}{\uparrow}}}
\newcommand{\downdown}{{{\downarrow}{\downarrow}}}

\newcommand{\lchiral}{l}
\newcommand{\Lchiral}{L}
\newcommand{\rchiral}{r}
\newcommand{\Rchiral}{R}
\newcommand{\Xchiral}{X}

\newcommand{\edual}{\hat{e}}
\newcommand{\kdual}{\hat{k}}
\newcommand{\ldual}{\hat{l}}

\newcommand{\alphac}{\tilde{\alpha}}
\newcommand{\kc}{\tilde{k}}
\newcommand{\onec}{\tilde{1}}
\newcommand{\pc}{\tilde{p}}
\newcommand{\Lc}{\tilde{L}}
\newcommand{\Nc}{\tilde{N}}
\newcommand{\Xc}{\tilde{X}}
\newcommand{\zc}{\tilde{z}}

\newcommand{\spinordot}{{\mkern2mu \cdot}}

% bold
\newcommand{\ba}{\bm{a}}
\newcommand{\bA}{\bm{A}}
\newcommand{\balpha}{\bm{\alpha}}
\newcommand{\bb}{\bm{b}}
\newcommand{\bbeta}{\bm{\beta}}
\newcommand{\bB}{\bm{B}}
\newcommand{\bC}{\bm{C}}
\newcommand{\be}{\bm{e}}
\newcommand{\bedual}{\bm{\edual}}
\newcommand{\bE}{\bm{E}}
\newcommand{\bepsilon}{\bm{\epsilon}}
\newcommand{\bF}{\bm{F}}
\newcommand{\bgamma}{\bm{\gamma}}
\newcommand{\bGamma}{\bm{\Gamma}}
\newcommand{\bH}{\bm{H}}
\newcommand{\bj}{\bm{j}}
\newcommand{\bk}{\bm{k}}
\newcommand{\bkc}{\tilde{\bm{k}}}
\newcommand{\bl}{\bm{l}}
\newcommand{\bldual}{\bm{\ldual}}
\newcommand{\bL}{\bm{L}}
\newcommand{\blambda}{\bm{\lambda}}
\newcommand{\bmm}{\bm{m}}
\newcommand{\bM}{\bm{M}}
\newcommand{\bn}{\bm{n}}
\newcommand{\bN}{\bm{N}}
\newcommand{\bomega}{\bm{\omega}}
\newcommand{\bp}{\bm{p}}
\newcommand{\bP}{\bm{P}}
\newcommand{\bq}{\bm{q}}
\newcommand{\bR}{\bm{R}}
\newcommand{\bS}{\bm{S}}
\newcommand{\bsigma}{\bm{\sigma}}
\newcommand{\bT}{\bm{T}}
\newcommand{\bV}{\bm{V}}
\newcommand{\bW}{\bm{W}}
\newcommand{\bx}{\bm{x}}
\newcommand{\bX}{\bm{X}}
\newcommand{\bz}{\bm{z}}
\newcommand{\bY}{\bm{Y}}

% groups
\newcommand{\Cl}{\textrm{Cl}}
\newcommand{\EE}{E}
\newcommand{\FF}{F}
\newcommand{\GG}{G}
\newcommand{\GL}{\textrm{GL}}
\newcommand{\OO}{\textrm{O}}
\newcommand{\PSL}{\textrm{PSL}}
\newcommand{\SL}{\textrm{SL}}
\newcommand{\SO}{\textrm{SO}}
\newcommand{\spp}{\textrm{sp}}
\newcommand{\Sp}{\textrm{Sp}}
\newcommand{\Spin}{\textrm{Spin}}
\newcommand{\SU}{\textrm{SU}}
\newcommand{\U}{\textrm{U}}
\newcommand{\USp}{\textrm{USp}}

% complex structure
\newcommand{\II}{{\cal I}}

\newcommand{\unit}[1]{\, {\rm #1}}		% units are roman

\newcommand\Ttab{\rule{0pt}{2.6ex}}		% Top strut in table
\newcommand\Btab{\rule[-1.2ex]{0pt}{0pt}}	% Bottom strut in table

\newcommand{\Lag}{L}
\newcommand{\ls}{\ell_\textrm{s}}

% reverse arrow accent
\makeatletter
\DeclareRobustCommand{\cev}[1]{%
  \mathpalette\do@cev{#1}%
}
\newcommand{\do@cev}[2]{%
  \fix@cev{#1}{+}%
  \reflectbox{$\m@th#1\vec{\reflectbox{$\fix@cev{#1}{-}\m@th#1#2\fix@cev{#1}{+}$}}$}%
  \fix@cev{#1}{-}%
}
\newcommand{\fix@cev}[2]{%
  \ifx#1\displaystyle
    \mkern#23mu
  \else
    \ifx#1\textstyle
      \mkern#23mu
    \else
      \ifx#1\scriptstyle
        \mkern#22mu
      \else
        \mkern#22mu
      \fi
    \fi
  \fi
}
\makeatother

\section{Introduction}
\label{intro-sec}

This is the second of a pair of papers advocating in favour of
classic nonsupersymmetric, tachyonic, bosonic string theory,
reincarnated not as a theory of the strong force alone,
but as a theory of all the forces, as befits a string theory.
As emphasized in Paper~I \cite{Hamilton:2026a},
the great advantage of the old bosonic string theory is that it correctly
reproduces the algebraic relation between fermions and bosons
seen in the standard model, whereas supersymmetry does not.
The traditional arguments against bosonic string theory are critiqued
by \cite{Hamilton:2026}.

Paper~I \cite{Hamilton:2026a} considered a theory
in which fermions occupy a D-brane boundary of open bosonic strings,
and, as in heterotic theory \cite{Gross:1985a},
bosonic strings fill out the additional dimensions
of a compactification torus of a gauge group.
A key constraint on open strings with fermionic endpoints
is the Chan-Paton \cite{Paton:1969} condition that the gauge group transform
in a tensor representation of the spinor representation.
As first pointed out by
\cite{Georgi:1975,Fritzsch:1975},
the fermions of a generation of the standard model
fit neatly into the spinor representation of $\Spin(10)$.
The Brauer-Weyl (1935) theorem \cite{Brauer:1935}
states that the algebra of outer (tensor) products of
the spinor representation of a spin group $\Spin(K,M)$ in $K{+}M$ spacetime
dimensions is isomorphic to the Clifford algebra $\Cl(K,M)$
of multivectors of grades 0 to $K{+}M$.
The Chan-Paton constraint then requires that the gauge group
be the group $G^2(10) = \U(16)$ \cite{Shirokov:2016}
generated by multivectors of grade 2~(mod~4) in the Clifford algebra $\Cl(10)$,
Table~1 of \cite{Hamilton:2026a}.

As pointed out by \cite{Hamilton:2022b},
the Weyl degrees of freedom of each $\Spin(10)$ spinor can be
accommodated by adding just 1 extra bit, the time bit, or $t$-bit,
to the 5 weak and colour bits $y,z,r,g,b$ of $\Spin(10)$ spinors,
enlarging the Clifford algebra to $\Cl(11,1)$.
As noted in \cite{Hamilton:2026a},
the $\U(1)_{yzrgb}$ factor in
$\U(16) = \U(1)_{yzrgb} \times \SU(16)$
is generated by the 10 dimensional pseudoscalar $I_{yzrgb}$ of $\Cl(10)$.
The momentum and spin of an on-shell fermion or gauge boson
defines a preferred frame aligned with the time and longitudinal
directions $\im \bgamma^-_t$ and $\bgamma^+_t$;
the pseudoscalar $I_{yzrgb}$ generates
the 10 dimensional plane transverse to those dimensions.
The well-known coincidence of $\Cl(10)$ and Dirac $\Cl(3,1)$ chiralities
implies that $I_{yzrgb}$ can be interpreted as generating
a transverse spatial rotation of the 3+1 large spacetime dimensions.
The 3+1 dimensional Lorentz algebra is completed by
a Lorentz boost $I_t = \im \bgamma^+_t \bgamma^-_t$
in the null plane formed by the time dimension $\bgamma_0 = \im \bgamma^-_t$
and its longitudinal spatial partner $\bgamma^+_t$;
and by the generator
$ \bgamma^+_t \bgamma^+_y \bgamma^+_z \bgamma^+_r \bgamma^+_g \bgamma^+_b$
of a spatial rotation that coherently flips all 6 bits
while preserving their relative alignment.
The generators of the 3+1 Lorentz algebra are given in terms of
$\Cl(11,1)$ multivectors by eqs.~(21) of \cite{Hamilton:2026a},
and the corresponding 3+1 vectors of the Dirac algebra
are given by eqs.~(22) of \cite{Hamilton:2026a}.
The Dirac algebra commutes with the algebra of the
internal $\SU(16)$ gauge group,
as required by the Coleman-Mandula theorem \cite{Coleman:1967,Mandula:2015},
provided that all imaginary generators of $\SU(16)$ are adjusted
by multiplying them by the 10 dimensional chiral operator
$\varkappa_{yzrgb}$,
adjustment~(24) of \cite{Hamilton:2026a}.
The adjustment ensures that
when the 3+1 dimensionsal spacetime is rotated into a different frame,
the internal gauge algebra remains unchanged,
with spinors and their all-bit-flips carrying the same $t,y,z,r,g,b$ charges.

Paper~I \cite{Hamilton:2026a} contemplated a possible generalization
in which the fermionic D-brane has $N$ rather than 10 compact dimensions,
concluding that $N = 2$~(mod~8), consistent with $N = 10$.

For $N = 10$,
the fermionic D-brane fills out $N{+}2 = 12$ spacetime dimensions.
The bosonic compactification torus has dimension equal to the rank 15
of the gauge group $\SU(16)$,
for a total of $12{+}15 = 27$ spacetime dimensions,
one more than the 26 dimensions
required by anomaly-free bosonic string theory.

However, the gauge group today is thoroughly broken
from its primordial $\SU(16)$ state.
\cite{Hamilton:2022b} concluded that the grand Higgs field
that causes grand symmetry breaking
by acquiring a nonzero expectation value $\langle \bT \rangle$ is
\cite[eq.~(46)]{Hamilton:2022b}
proportional to the $t$-bivector $\im \bgamma^+_t \bgamma^-_t$
multiplied by the colour chiral operator $\varkappa_{rgb}$,
\begin{equation}
\label{Higgsnuvac}
  \langle \bT \rangle
  =
  - \im
  \langle T \rangle
  \bgamma^+_t \bgamma^-_t
  \varkappa_{rgb}
  =
  \langle T \rangle \varkappa_{trgb}
  =
  \im \langle T \rangle I_{trgb}
  \ .
\end{equation}
The grand Higgs field $\langle \bT \rangle$, equation~(\ref{Higgsnuvac}),
preserves the generators of $\SU(16)$ that commute with $I_{rgb}$,
and breaks the generators of $\SU(16)$ that fail to commute with $I_{rgb}$.
The grand Higgs field $\langle \bT \rangle$ breaks $\SU(16)$ to
\begin{equation}
\label{SU16SU8SU8}
  \SU(16)
  \rightarrow
  \U(1)_{rgb} \times \SU(8)_R \times \SU(8)_L
  \ ,
\end{equation}
where $\U(1)_{rgb}$ is the abelian group generated by $I_{rgb}$.
Whereas before grand symmetry breaking
the 10 dimensional pseudoscalar $I_{yzrgb}$
generated a transverse spatial rotation,
after grand symmetry breaking
the colour pseudoscalar $I_{rgb}$
generates a transverse spatial rotation.
The Lorentz algebra after grand symmetry breaking is given
by equations~(\ref{lorentzspin10ew})
and the corresponding Dirac algebra
by equations~(\ref{vectorsspin10ew}),
reproduced from eqs.~(24) and~(25) of \cite{Hamilton:2022b}
or eqs.~(25) and~(26) of \cite{Hamilton:2026a}.
Once again,
the Dirac algebra commutes with the algebra of the
internal $\SU(8)_R \times \SU(8)_L$ gauge group,
as required by the Coleman-Mandula theorem \cite{Coleman:1967,Mandula:2015},
provided that all imaginary generators of $\SU(8)_R \times \SU(8)_L$
are adjusted by multiplying them by the colour chiral operator
$\varkappa_{rgb}$,
adjustment~(31) of \cite{Hamilton:2026a},
analogous to the adjustment~(24) of \cite{Hamilton:2026a}
in the case of $\SU(16)$.
Again, the adjustment
ensures that when the spacetime is rotated into a different frame,
the internal gauge algebra remains unchanged,
with spinors and their all-bit-flips carrying the same $t,y,z,r,g,b$ charges.

\cite{Hamilton:2022b} proposed that
the gauge group before grand symmetry breaking would be $\Spin(11,1)$
or possibly $\Spin(10,1)$,
and spacetime would correspondingly have 11+1 or 10+1 dimensions.
The bosonic string theory of \cite{Hamilton:2026a}
points to a different conclusion,
that there are 3+1 large spacetime dimensions before as well as after
grand symmetry breaking, and the primordial gauge group was $\SU(16)$.
Other features of grand symmetry breaking noted by \cite{Hamilton:2022b}
remain unchanged:
the grand Higgs field $\langle \bT \rangle$ is available to
drive cosmological inflation;
and it generates a Majorana mass for the right-handed neutrino
by flipping its $t$-bit.

After grand symmetry breaking,
the compact internal group is
\begin{equation}
\label{SU8SU8}
  \SU(8)_R \times \SU(8)_L
  \ ,
\end{equation}
which has rank $7{+}7 = 14$.
The 12 dimensions of the fermionic D-brane
combine with the 14 dimensions of the bosonic compactification torus
to make a total of
$12{+}14 = 26$,
which is the correct number of dimensions for a bosonic string theory.
The gauge group undergoes more symmetry breaking,
but if the proposed bosonic string theory is correct,
then the compactification torus must continue to be that of
$\SU(8)_R \times \SU(8)_L$ down to the present low energy era.

Paper~I \cite{Hamilton:2026a}
confined itself to figuring out the possible geometry
of the fermionic D-brane and bosonic compactification torus,
as summarized above.
The purpose of the present paper is to explore the stringy
aspects of the theory.
Section~\ref{anomalySUn-sec}
shows that the proposed bosonic string theory has no gauge or gravitational
anomalies.
Section~\ref{modes-sec}
identifies the massless and tachyonic eigenmodes of the bosonic string;
this is largely textbook material,
except that it takes into account the nontrivial curvature of the
fermionic D-brane.
An important result is that the string equations of motion~(\ref{eqmotz})
in a curved space
admit open-string solutions that are purely holomorphic (right-moving)
or purely antiholomorphic (left-moving),
without an associated closed-string solution
(which would be a linear combination of holomorphic and antiholomorphic modes).
Section~\ref{closed-sec} considers closed-string solutions;
again this is largely textbook material,
except that, having no ends on the fermionic D-brane,
closed strings must be not only chargeless but completely neutral
under all internal gauge transformations
(by contrast the photon is chargeless, but is not a gauge scalar,
since it transforms under the electromagnetic symmetry $\U(1)_Q$).
The only admissible closed-string massless solutions are the spin~2 graviton,
the spin~0 dilaton, and a spin~0 pseudoscalar 2-form.
Section~\ref{dilaton-sec} comments on the possibility that the
spin~0 dilaton or pseudoscalar could be the cosmological dark matter.
Section~\ref{Dbrane-sec}
finds the eigenstates of fermions on the D-brane.
%Section~\ref{generation-sec}
%reminds that the number of fermion generations equals $\tfrac{1}{2} |\chi|$,
%half the absolute value of the Euler characteristic $\chi$ of the D-brane.
Section~\ref{conclusion-sec} summarises the conclusions.

\section{No anomalies}
\label{anomalySUn-sec}

Gauge theories are classically gauge invariant,
but in quantum field theory gauge invariance can be destroyed by
quantum anomalies,
which must vanish for a gauge group to be consistent.
Quantum anomalies exist only in chiral theories,
hence only in even dimensions.
In $\Cl(11,1)$, the number of dimensions is 12,
the dimension of the Clifford algebra of the fermions.

In even $2n$ dimensions,
quantum anomalies potentially arise from a Feynman diagram in which
a chiral loop has $n{+}1$ vertices attached to bosonic legs.
The chiral loop can be either a fermion,
either spin~$\tfrac{1}{2}$ or spin~$\frac{3}{2}$,
or an {(anti-)}Hodge-self-dual multivector field
\cite{Alvarez-Gaume:1983b,Alvarez-Gaume:2022,Bilal:2008}.
The anomaly is called a gauge anomaly if the bosons are gauge (spin~1) bosons,
or a gravitational anomaly if they are gravitational (spin~2) bosons,
or a mixed anomaly if a combination of both.
A gauge theory is anomaly-free if the overall sum gauge+gravitational+mixed
of the contributions of all types of anomaly vanishes.

Spin~$\frac{3}{2}$ fermions, gravitinos,
occur only in supersymmetric theories;
and anomalous (anti-)Hodge-self-dual fields and
pure gravitational anomalies exist only in $2{+}4n$ dimensions
\cite{Alvarez-Gaume:1983b,Alvarez-Gaume:2022,Bilal:2008}.
So in a nonsupersymmetric theory in $4n$ dimensions,
the only possible quantum anomalies are gauge or mixed anomalies
from spin~$\tfrac{1}{2}$ fermions.

A sufficient condition for the spin~$\tfrac{1}{2}$ contribution to the total
gauge anom\-aly to vanish is that right- and left-handed fermions transform
in matching representations of the gauge group, such that
the fermions could (in principle) be combined into massive Dirac fermions
\cite{Alvarez-Gaume:1983b,Alvarez-Gaume:2022,Bilal:2008,Yamatsu:2017}.
%\cite{Banks:1976yg,Okubo:1977}
%\cite[\S7.1]{Bilal:2008}.
This is precisely the situation in $\Cl(11,1)$ string theory.
Right-handed fermions (and antifermions)
transform in one representation of $\SU(16)$,
and their left-handed antifermion (and fermion) conjugates
transform in a matching $\SU(16)$ conjugate representation.
The same is true for the $\SU(8)_R \times \SU(8)_L$
and Pati-Salam $\Spin(4)_w \times \Spin(6)_c$ subgroups of $\SU(16)$.
%Similarly, all (anti)bosonic fields and their conjugates
%transform in matching right- and left-handed $\SU(16)$ representations,
%which follows from the fact that the generators of the adjoint representation
%are contained in the algebra of outer products of like-handed spinors.

Note that massless chiral (Weyl) fermions can in practice combine
into massive Dirac fermions only if they have not only opposite chirality
but also the same spin.
This becomes possible only after grand symmetry breaking of $\SU(16)$
to $\SU(8)_R \times \SU(8)_L$,
when spin becomes an eigenvalue of the colour chiral operator $\varkappa_{rgb}$
in place of the 10 dimensional chiral operator $\varkappa_{yzrgb}$.

In $2n$ dimensions,
mixed gauge-gravitational anomalies potentially arise
from a chiral loop of spin~$\frac{1}{2}$ fermions
attached to $n{+}1$ external boson legs
with an even number of gravitons
and an even/odd number of gauge bosons as $n{+}1$ is even/odd
\cite[\S9]{Alvarez-Gaume:1983b}.
The anomaly is proportional to the symmetrized trace over
an even/odd (as $n{+}1$ is even/odd)
number of like-handed gauge generators $\bgamma_K ... \bgamma_M$
\cite[eq.~(64)]{Alvarez-Gaume:1983b},
\begin{equation}
\label{eipx11}
  \Sym \Tr ( \bgamma_K ... \bgamma_M )
  \ .
\end{equation}
Gauge groups satisfying the Chan-Paton condition, and subgroups thereof,
are generated by multivectors $\bgamma_K$ of grade $\hat{2} = 2$~(mod~4).
Symmetrized products of generators satisfy
$\{ \hat{2} , \hat{2} \} = \hat{0}$ and
$\{ \hat{0} , \hat{2} \} = \hat{2}$
\cite[eqs.~(2)]{Hamilton:2026a}.
Therefore symmetrized products of even and odd numbers
of generators have grade $\hat{0}$ and $\hat{2}$ respectively.
The only multivector that has non-vanishing trace is the grade~0 scalar, 1.
A subtlety is that imaginary generators must be multiplied
by $\varkappa_{yzrgb}$ before grand symmetry breaking
\cite[(24)]{Hamilton:2026a},
or by $\varkappa_{rgb}$ after grand symmetry breaking
\cite[(31)]{Hamilton:2026a},
and a multivector of grade $\hat{2}$ would become one of grade $\hat{0}$
when multiplied by one of those two multivectors.
However, the only multivectors that yield the grade~0 scalar 1 on
multiplication by $\varkappa_{yzrgb}$ or $\varkappa_{rgb}$ are
$\varkappa_{yzrgb}$ or $\varkappa_{rgb}$ themselves,
and those multivectors are specifically part of the spacetime (Lorentz)
algebra, and not part of the internal gauge algebra.
The upshot is that, for gauge groups satisfying the Chan-Paton condition,
mixed anomalies vanish in $4n$ dimensions, where the number of external
gauge boson legs is odd,
but not in $4n{+}2$ dimensions.

In summary, in $4n$ dimensions,
the $\SU(16)$, $\SU(8)_R \times \SU(8)_L$, and Pati-Salam
gauge groups are all anomaly-free.
And of course the standard model, even though it breaks chiral symmetry,
is well known to be anomaly-free
\cite{Bilal:2008,Alvarez-Gaume:2022}.
%MIXED ANOMALY
%for the same underlying reason that chiral fermions can (and in fact do)
%combine into massive Dirac fermions.

It is perhaps worth emphasizing how straightforward the absence
of gauge anomalies is in the proposed $\Cl(11,1)$ string theory,
compared to standard superstring theory.
Formulae for gauge, gravitational, and mixed anomalies in arbitrary
dimensions were laid out in 1983
by {\'A}lvarez-Gaum{\'e} \& Witten
\cite{Alvarez-Gaume:1983b,Alvarez-Gaume:2022}.
They showed that the low-energy limit of Type~IIB string theory
was anomaly-free;
however, Type~IIB string theory has only closed strings,
therefore no gauge group.
If there is a gauge group, as in Type~I string theory,
that gauge group (in 10 spacetime dimensions) must have dimension 496,
and more specifically it must be one of
$\U(1)^{496}$, $\U(1)^{248} \times \EE_8$, $\EE_8 \times \EE_8$, or $\SO(32)$.
Green \& Schwarz had already discovered \cite{Schwarz:2012}
that gauge anomalies vanished in Type~I only for the gauge group $\SO(32)$
\cite{Green:1985},
and from \cite{Alvarez-Gaume:1983b}
they \cite{Green:1984}
were able to show that the total anomaly polynomial for Type~I $\SO(32)$
vanishes because it factorizes in a certain nontrivial way
involving the closed-string bosonic two-form
\cite[\S4]{Alvarez-Gaume:2022}.
Type~I $\SO(32)$ superstring theory was anomaly-free.
This remarkable result precipitated the first superstring revolution.

\section{Open strings}
\label{modes-sec}

This section identifies the massless and tachyonic
(negative mass-squared) eigenmodes of the open bosonic string.
This is not string field theory;
rather, the eigenmodes are just on-shell modes
that could be used as in- or out-states in a Feynman diagram.
The basic strategy is the worldsheet quantization procedure
familiar to string theorists; it was covered by \cite{Gross:1985a},
and can be found in textbooks or reviews
such as \cite{Green:1987a,Alvarez-Gaume:1990,Polchinski:1998a,Becker:2007,Angelantonj:2024}.
The analogous procedure in the field theory of particles
is called worldline quantization
\cite{Bern:1993,Edwards:2021}.
The approach followed in the present paper is the ``old covariant'' approach,
which involves choosing a conformally flat gauge for the worldsheet
metric of the string, and imposing that gauge choice as a constraint
on physical states.
The more elaborate BRST \cite{Becchi:1976} formalism elegantly encodes the
preservation of gauge symmetries
to each loop order in full quantum field theory;
but the old approach is adequate to identify in- and out-eigenstates
and their masses.

\subsection{Coordinates}
\label{coord-sec}

The bosonic string theory lives in 26 dimensions,
consisting of the time dimension $X^0$,
the longitudinal dimension $X^{11}$,
the 10 compact dimensions $X^1 , ... , X^{10}$ of the fermionic D-brane
%\footnote{The
%t on D-brane signifies the 10 transverse physical dimensions.
%Conventionally D$p$-brane refers to a brane with $p$ spatial dimensions,
%hence a worldvolume of $p{+}1$ dimensions,
%even though only $p{-}1$ transverse dimensions of the $p$-brane are physical.},
and the 14 dimensions $X^{13} , ... , X^{26}$
of the compactified $\SU(8)_R \times \SU(8)_L$ torus.
In a frame aligned with its momentum,
a boson or fermion has an eigenstate proportional to, locally,
\begin{equation}
\label{eipx11}
  \textrm{eigenstate}
  \propto
  \ee^{\im p \cdot X}
  =
  \ee^{\im ( p_0 X^0 + p_{11} X^{11} )}
\end{equation}
depending only on the time and longitudinal coordinates $X^0$ and $X^{11}$.
In other words, a Lorentz transformation of the large spacetime dimensions
removes all dependence of the free eigenstate
on the large transverse dimensions.

The usual starting point is to assume a flat (Minkowski) background spacetime.
Flat spacetime allows coordinates to be Fourier-transformed,
and the infinities that arise from infinite sums over Fourier modes
can be renormalized, equation~(\ref{dL0}),
leading on the one hand to a well-defined theory
and on the other to the conclusion that bosonic strings live in 26 dimensions.

The assumption of flat spacetime is not adequate for the present purpose,
because although the 14 coordinates of the bosonic torus are indeed
locally flat,
the 10 compact coordinates of the fermionic D-brane,
which becomes a Calabi-Yau manifold after Pati-Salam symmetry breaking
to the standard model \cite{Hamilton:2026a},
are decidedly nonflat.
However, if the string time coordinate is Wick-rotated into Euclidean signature,
$\tau \rightarrow \im \tau$,
and the string coordinates are assembled into a complex coordinate
$z = \ee^{(\tau + \im \sigma)/(\sqrt{2}\ls)}$, equations~(\ref{z}),
then the string wave equation~(\ref{eqmotz}) has open-string solutions
in which the 24 transverse coordinates are
all functions $X^\kappa(z)$ only of $z$ (right-moving, holomorphic), or else
all functions $X^\kappa(\zc)$ only of its conjugate $\zc$
(left-moving, antiholomorphic).
The usual Fourier transform can then be replaced with a Laurent expansion
in $z$ (or $\zc$),
and the usual renormalization argument~(\ref{dL0}) carries through.
%NO:
%The expansion as a Laurent series is valid provided that
%the coordinates $X^\kappa$ admit a complex structure.
%Indeed the vectors of the D-brane have a complex structure, generated by
%the 10 dimensional pseudoscalar $I_{yzrgb}$ before grand symmetry breaking,
%equation~(\ref{II10}),
%and by the colour pseudoscalar $I_{rgb}$ after grand symmetry breaking,
%equation~(\ref{II}).

Kaluza-Klein modes are generated by the mutually commuting diagonal generators
of the gauge group,
and there must be 24 of these, one for each transverse direction,
for renormalization~(\ref{dL0}) to succeed.
Besides the 14 Kaluza-Klein modes of the 14~torus,
there must be 10 Kaluza-Klein modes on the D-brane.
Given the nonflat geometry of the D-brane,
these are probably the only gauge modes on the D-brane.
Each Kaluza-Klein mode is a chargeless gauge boson
that generates a commuting $\U(1)$ symmetry.

In string theory, the longitudinal coordinate $X^{11}$ represents
position along the spatial length of the string,
which is unmeasurable except at the endpoints.
Oscillations of the string are measurable only in the 24 transverse directions,
and only these 24 directions are quantized.
The 14~torus is periodic,
and periodic boundary conditions impose
that the endpoints of a string connect to the same, albeit arbitrary, point.
The D-brane is compact, and compact boundary conditions again impose
that the endpoints of a string connect to the same, albeit arbitrary, point.
The endpoints attach to fermions on the D-brane,
and the endpoints oscillate along with oscillations of the D-brane
in the longitudinal direction,
the spatial direction orthogonal to the 24 transverse directions.
%Boundary conditions on the endpoints are thus
%Neumann in the 24 transverse directions,
%Dirichlet in the longitudinal direction.

Beware of interpreting the fermionic D-brane as being confined literally
to 10 spatial dimensions;
in the quantum field theory of particles (0-branes),
interactions are localized in position,
but free propagation between interactions is described
by a momentum eigenstate extended in position.
In the present case, an eigenstate of a free fermion
is an internal eigenstate of the compact D-brane,
and a momentum eigenstate in the time and longitudinal directions,
proportionality~(\ref{eipx11}).
The propagation of fermions is addressed in \S\ref{Dbrane-sec}.

\subsection{String equations of motion}
\label{stringeqmot-sec}

Let $\sigma^\alpha = \{ \tau , \sigma \}$
be the two worldsheet coordinates of the string,
and let $X^\mu(\sigma^\alpha)$ be the 26 coordinates of the string
in the ambient spacetime.
The 26 coordinates consist of
the time coordinate $X^0$ and the longitudinal coordinate $X^{11}$,
the 10 coordinates $X^1 , ... , X^{10}$ of the fermionic D-brane,
and the 14 coordinates $X^{13} , ... , X^{26}$ of the 14 dimensional torus.

The induced 2~dimensional metric $h_{\alpha\beta}$
of the worldsheet of the string,
satisfying $\dd s^2 = h_{\alpha\beta} \, \dd \sigma^\alpha \dd \sigma^\beta$,
is related to the 26~dimensional metric $g_{\mu\nu}$
of the background spacetime,
satisfying $\dd s^2 = g_{\mu\nu} \, \dd X^\mu \dd X^\nu$,
by
\begin{equation}
\label{hab}
  h_{\alpha\beta}
  =
  g_{\mu\nu}
  \frac{\partial X^\mu}{\partial \sigma^\alpha}
  \frac{\partial X^\nu}{\partial \sigma^\beta}
  =
  g_{\mu\nu}
  U_\alpha{\vphantom{U}}^\mu
  U_\beta{\vphantom{U}}^\nu
  %=
  %\eta_{ab} e^a{}_\alpha e^b{}_\beta
  \ ,
\end{equation}
where $U_\alpha{\vphantom{U}}^\mu \equiv \partial X^\mu / \partial \sigma^\alpha$
are velocities.
Worldsheet indices $\alpha$ are raised and lowered with
the worldsheet metric $h_{\alpha\beta}$,
while the indices $\mu$ of the background spacetime are raised and lowered with
the spacetime metric $g_{\mu\nu}$.
Let the string action be the usual Nambu-Goto \cite{Goto:1971} action
\begin{equation}
\label{nambugotoaction}
  S
  =
  \int_{\textrm{i}}^{\textrm{f}}
  \Lag \,
  \ddi{2} \sigma^{01}
  %\dd \tau \wedgie \dd \sigma
  \ ,
\end{equation}
with string Lagrangian
\begin{equation}
\label{nambugotolag}
  \Lag ( X^\mu , U_\alpha{\vphantom{U}}^\mu )
  =
  - T \sqrt{-h}
  =
  - T \sqrt{- \lvert g_{\mu\nu} U_\alpha{\vphantom{U}}^\mu{} U_\beta{\vphantom{U}}^\nu \rvert}
  \ ,
\end{equation}
where $h \equiv \lvert h_{\alpha\beta} \rvert$
is the (negative) determinant of the worldsheet metric,
and $T$ is the tension,
the mass per unit length, of the string.
%related to
%%the slope $\alpha^\prime$ of the Regge parameter and
%the string length scale $\ls$ by
%\begin{equation}
%  T
%  %\equiv
%  %\frac{1}{2\pi\alpha^\prime}
%  \equiv
%  \frac{1}{\pi \ls^2}
%  %\ , \quad
%  %\ls
%  %\equiv
%  %\frac{1}{\sqrt{\pi T}}
%  %\equiv
%  %\sqrt{2 \alpha^\prime}
%  .
%\end{equation}
%In units $\ls = 1$, the string tension is $T = 1/\pi$.
The momenta $P^\alpha{}_\mu$ conjugate to the coordinates $X^\mu$ are
\begin{equation}
\label{momentum}
  P^\alpha{}_\mu
  \equiv
  \frac{\partial \Lag}{\partial U_\alpha{\vphantom{U}}^\mu}
  =
  -T \sqrt{-h} h^{\alpha\beta} g_{\mu\nu}
  \frac{\partial X^\nu}{\partial \sigma^\beta}
  %=
  %-T \sqrt{-h} h^{\alpha\beta} g_{\mu\nu} U_\beta{\vphantom{U}}^\nu
  %=
  %-T \sqrt{-h} U^\alpha{}_\mu
  \ .
\end{equation}
The Hamiltonian equations of motion~(\ref{hamstring}) for
the coordinates $X^\mu$ and their conjugate momenta $P^\alpha{}_\mu$
are derived in Appendix~\ref{braneaction-sec}.
The derivation is fully covariant, valid for arbitrary worldsheet
and spacetime metrics $h_{\alpha\beta}$ and $g_{\mu\nu}$.

It is built into the Nambu-Goto action~(\ref{nambugotoaction})
that the string has a vacuum equation of state,
with worldsheet energy-momentum proportional to the worldsheet metric,
equation~(\ref{Tbrane}),
\begin{equation}
\label{Tstring}
  T_{\alpha\beta} = -T h_{\alpha\beta}
  \ ,
\end{equation}
with $T$ the tension, the mass per unit length of the string.
%It is commonly asserted in the textbooks that the energy-momentum
%of the string must vanish identically, but this is incorrect.
%Indeed the energy-momentum would be forced to be zero by the Einstein equations
%if it were insisted that the spacetime be absolutely flat (Minkowski);
%but in quantum field theory it is standard
%to consider fields propagating in flat spacetime
%without taking into account the back-reaction of the field on the spacetime.
The energy-momentum (\ref{Tstring}) is automatically covariantly conserved
because the metric is covariantly constant, equation~(\ref{DTbrane}).

The string action~(\ref{nambugotoaction}) is reparametrization invariant,
that is, invariant under arbitrary coordinate transformations of the
2 worldsheet coordinates $\sigma^\alpha$.
These 2 symmetries allow the worldsheet metric $h_{\alpha\beta}$
to be transformed to conformally flat form, equal to
an overall conformal factor $\rho(\tau,\sigma)^2$ multiplied by
the Minkowski metric $\eta_{\alpha\beta}$ in 2 spacetime dimensions,
\begin{equation}
\label{hflat}
  h_{\alpha\beta} = \rho^2 \eta_{\alpha\beta}
  \ .
\end{equation}
%The choice of a conformally flat worldsheet metric can be made
%even if the background spacetime is nonflat.
As shown in Appendix~\ref{braneaction-sec},
the equations of motion are conformally invariant,
meaning unchanged by the choice of conformal factor $\rho(\tau,\sigma)^2$.
For the conformally flat choice~(\ref{hflat}) of worldsheet metric,
the factor $\sqrt{-h} h^{\alpha\beta}$ in the expression~(\ref{momentum})
for the momenta reduces to $\sqrt{-\eta} \eta^{\alpha\beta}$,
so the momenta $P^\alpha{}_\mu$ conjugate to $X^\mu$ simplify to
\begin{equation}
\label{momentumflat}
  P^\alpha{}_\mu
  %=
  %-T \sqrt{-h} h^{\alpha\beta} g_{\mu\nu}
  %\frac{\partial X^\nu}{\partial \sigma^\beta}
  =
  -T \sqrt{-\eta} \eta^{\alpha\beta} g_{\mu\nu}
  \frac{\partial X^\nu}{\partial \sigma^\beta}
  \ ,
\end{equation}
which inverts to
\begin{equation}
\label{dXflat}
  \frac{\partial X^\mu}{\partial \sigma^\alpha}
  =
  -\frac{1}{T \sqrt{-\eta}} \eta_{\alpha\beta} g^{\mu\nu} P^\beta{}_\nu
  \ .
\end{equation}
With respect to coordinates $\{ \tau , \sigma \}$,
the determinant of the Minkowski metric is $\eta = -1$;
but the determinant may differ from $-1$ for other choices of coordinates.
%Equations~(\ref{momentumflat}) and~(\ref{dXflat}) hold regardless of whether
%the spacetime metric $g_{\mu\nu}$ is or is not flat.
%These 2+1 symmetries allow the worldsheet metric $h_{\alpha\beta}$
%to be chosen arbitrarily.
%A simplifying choice is to set the worldsheet metric
%equal to the Minkowski metric in 2 spacetime dimensions,
%\begin{equation}
%\label{hflat}
%  h_{\alpha\beta} = \eta_{\alpha\beta}
%%  =
%%  \left(
%%  \begin{array}{cc}
%%  -1 & 0 \\ 0 & 1
%%  \end{array}
%%  \right)
%  \ .
%\end{equation}
%The choice of a flat worldsheet metric can be made even if the background
%spacetime is nonflat.
In the conformally flat gauge~(\ref{hflat}),
the equation of motion~(\ref{hamstring2}) for string coordinates
in an arbitrary spacetime metric $g_{\mu\nu}$ is the wave equation
\begin{equation}
\label{eqmot}
  \eta^{\alpha\beta} \left(
  \partial_\alpha \partial_\beta X^\kappa
  -
  \Gamma^\kappa_{\mu\nu}
  \partial_\alpha X^\mu
  \partial_\beta X^\nu 
  \right)
  =
  0
  \ ,
\end{equation}
where $\Gamma^\kappa_{\mu\nu}$ are torsion-free (symmetric in $\mu\nu$)
coordinate connections, also known as Christoffel symbols.

It is advantageous to introduce left- and right-moving null worldsheet
coordinates $\{\sigma^+,\sigma^-\}$ defined by
\begin{equation}
\label{sigmanull}
  \sigma^\pm \equiv
  \tfrac{1}{\sqrt{2}} ( \tau \pm \sigma )
  \ .
\end{equation}
The Minkowski metric with respect to null coordinates is
\begin{equation}
\label{hnull}
  \eta_{\alpha\beta}
  =
  \left(
  \begin{array}{cc}
  \eta_{++} & \eta_{+-} \\ \eta_{-+} & \eta_{--}
  \end{array}
  \right)
  =
  \left(
  \begin{array}{cc}
  0 & -1 \\ -1 & 0
  \end{array}
  \right)
  \ .
\end{equation}

Now apply a Wick rotation $\tau \rightarrow \im \tau$ to the
worldsheet time coordinate, and define the right-moving complex coordinate $z$
and its left-moving complex conjugate $\zc$ by
\begin{equation}
\label{z}
      z \equiv \ee^{( \tau + \im \sigma ) / (\sqrt{2} \ls) } = \ee^{-\im \sigma^- / \ls}
  \ , \quad
  \zc \equiv \ee^{( \tau - \im \sigma ) / (\sqrt{2} \ls) } = \ee^{-\im \sigma^+ / \ls}
  \ ,
\end{equation}
where $\ls$ is a fundamental length scale, the string scale.
The worldsheet metric with respect to the complex coordinates
$\{ z, \zc \}$ is still conformally flat,
the conformal factor $\rho^2$ being changed to $\ls^2 \rho^2 / (z\zc)$.
The (now Euclideanized) Minkowski metric with respect to the complex coordinates
$\{ z, \zc \}$ is
\begin{equation}
\label{hz}
  \eta_{\alpha\beta}
  =
  \left(
  \begin{array}{cc}
  \eta_{zz} & \eta_{z\zc} \\ \eta_{\zc z} & \eta_{\zc{\zc}}
  \end{array}
  \right)
  =
  \left(
  \begin{array}{cc}
  0 & 1 \\ 1 & 0
  \end{array}
  \right)
  \ .
\end{equation}
In terms of the complex coordinates $\{z,\zc\}$,
the wave equation~(\ref{eqmot}) is
\begin{equation}
\label{eqmotz}
  \partial_z \partial_{\zc} X^\kappa
  -
  \Gamma^\kappa_{\mu\nu}
  \partial_z X^\mu
  \partial_{\zc} X^\nu 
  =
  0
  \ .
\end{equation}

The 14 coordinates of the bosonic torus are flat,
meaning that their metric is Euclidean,
and that the metric of the remaining coordinates is independent
of the 14 bosonic coordinates.
For a flat coordinate $X^\kappa$,
the coordinate connections $\Gamma^\kappa_{\mu\nu}$ vanish,
and the general solution of the wave equation~(\ref{eqmotz})
is a sum $X^\kappa(z) + \Xc^\kappa(\zc)$
of functions of $z$ and $\zc$.
But equation~(\ref{eqmotz}) also has solutions in which
all coordinates are functions $X^\kappa(z)$ only of $z$
(holomorphic),
or alternatively
all coordinates are functions $X^\kappa(\zc)$ only of $\zc$
(antiholomorphic).
These are open-string solutions,
with $X^\kappa(z)$ and $X^\kappa(\zc)$ representing
purely right-moving and purely left-moving solutions respectively.
%For nonflat coordinates,
%closed string solutions of the wave equation~(\ref{eqmotz})
%are functions $X^\kappa(z,\zc)$ of both $z$ and $\zc$,
%and do not separate as a simple sum of right- and left-moving solutions.

%Kaluza-Klein modes are $\U(1)$ gauge modes associated with
%each coordinate $X^\kappa$ on either
%the fermionic D-brane or the bosonic 14-torus.
%Each $\U(1)$ mode has the geometry of a flat 1-dimensional torus,
%for which the connection vanishes,
%so each Kaluza-Klein mode admits a closed string solution
%$X^\kappa(z) + \Xc^\kappa(\zc)$.

\subsection{The (anti-)holomorphic structure}
\label{holo-sec}

Conjugation transforms the right-moving complex coordinate $z$
into its left-moving conjugate $\zc$,
transforming holomorphic into antiholomorphic modes.
In accordance with the usual principle of quantum field theory,
each mode combines a forward-in-time particle with a backward-in-time
antiparticle,
as in the expressions~(\ref{XPmua}).
Thus the transformation between holomorphic and antiholomorphic
is not a transformation between particles and antiparticles.
Rather, the transformation between holomorphic and antiholomorphic
is a transformation between the factors $\SU(8)_R$ and $\SU(8)_L$
of the gauge group.
The two factors operate on fields of opposite
weak chirality $R$ and $L$,
the eigenvalue of the weak chiral operator $\varkappa_{yz}$.
The modes of $\SU(8)_R$ constitute right-handed fermions and bosons
together with their left-handed antifermion and antiboson partners,
while
the modes of $\SU(8)_L$ constitute left-handed fermions and bosons
together with their right-handed antifermion and antiboson partners.
The complex conjugate $\zc$ of $z$ is denoted with a tilde
rather than an overbar,
the overbar being reserved to denote conjugation,
the transformation between particles and antiparticles
\cite[\S2]{Hamilton:2026a}.

It is only after grand symmetry breaking of $\SU(16)$ to
$\SU(8)_R \times \SU(8)_L$
that the division into separate holomorphic and antiholomorphic modes
becomes possible.
This is consistent with the conclusion that
the theory is a string theory only after grand symmetry breaking,
because only after grand symmetry breaking is the total number of dimensions
equal to 26.

\subsection{Open-string solutions}
\label{open-sec}

The ends of bosonic open strings terminate
at points on the compact fermionic D-brane.
These endpoints, representing spinors, also have coordinates
on the 14 dimensional bosonic compactification torus,
and they can be identified with vertices on the torus.
Vertices of the torus are periodically identified.
Although the endpoints of the string are two different points on the string,
they attach to the same point on the 14~torus.
The 14 coordinates satisfy periodic boundary conditions
\begin{equation}
\label{bcs}
  X^\mu(\sigma^\pm)
  =
  X^\mu(\sigma^\pm + 2\pi \ls)
  \ .
\end{equation}

The 14 bosonic coordinates are flat,
for which the general solution to the wave equation~(\ref{eqmot})
is a sum of left- and right-moving modes
$X^\mu(\sigma^+)$ and $X^\mu(\sigma^-)$.
Left- and right-moving eigenstates
satisfying periodic boundary conditions~(\ref{bcs})
take the form $\sim \ee^{-\im m \sigma^\pm / \ls}$ with integral $m$.
The integer $m$ is a quantum number labelling the Kaluza-Klein level.
The 14~dimensional bosonic torus has nontrivial periodicity,
and in this case the $m = 0$ mode admits additional degrees of freedom.
In the spatial $\sigma$ direction,
these additional degrees of freedom correspond to integral winding numbers
$l_i$ that count the number of times the string winds around the 14~torus
in each of the $\be_i$ directions
(recall that the endpoints of the string on the 14~torus are periodically
identified).
To ensure $\tau \leftrightarrow \sigma$ symmetry,
there must be matching degrees of freedom in the time $\tau$ direction,
and these correspond to integral momenta $k_i$
that measure the frequency in the dual $\bedual_i$ directions.
Thus the expansion of the coordinate $X^\mu$ takes the form
($\tau$ in equation~(\ref{Xmuts}) is the un-Wick-rotated time coordinate)
\begin{equation}
\label{Xmuts}
  X^\mu(\tau,\sigma)
  =
  x^\mu
  +
  k^\mu \tau
  +
  l^\mu \sigma
  +
  \mbox{oscillators}
  \ ,
\end{equation}
where ``oscillators'' denotes modes $\sim \ee^{-\im m \sigma^\pm / \ls}$
with $m \,{\neq}\, 0$, and
\begin{equation}
\label{kmulmu}
  k^\mu \equiv \sum_i k_i \edual^\mu_i
  \ , \quad
  l^\mu \equiv \sum_i l_i e^\mu_i
  \ .
\end{equation}
%or equivalently
%\begin{equation}
%\label{kmulmub}
%  \bk \equiv \sum_i k_i \bedual_i
%  \ , \quad
%  \bl \equiv \sum_i l_i \be_i
%  \ .
%\end{equation}
The spatial index $\mu$ on $e^\mu_i$ (or its dual $\edual^\mu_i$)
replaces the spatial index $j$ on $e_{ij}$ (or its dual $\edual_{ij}$)
used in \S4 of Paper~I \cite{Hamilton:2026a};
the meaning is unchanged.
The coordinates $X^\mu$ are unchanged by a duality transformation
that swaps the 2 string coordinates and simultaneously swaps
the momentum and winding modes,
\begin{equation}
\label{Tduality}
  \tau \leftrightarrow \pm\sigma
  \ , \quad
  k^\mu \leftrightarrow \pm l^\mu
  \ ,
\end{equation}
where the $\pm$ signs are $+$ for left-moving and $-$ for right-moving,
and in which $k^\mu$ is expressed in the $e_a^\mu$ basis
and $l^\mu$ is expressed in the dual $\edual^\mu_i$ basis,
\begin{equation}
\label{hatkmulmu}
  k^\mu = \sum_i \hat{l}_i e^\mu_i
  \ , \quad
  l^\mu = \sum_i \hat{k}_i \edual^\mu_i
  \ .
\end{equation}
In the dual description, the momentum and winding number
on the torus are the integers $\pm \hat{k}_i$ and $\pm\hat{l}_i$.

Without loss of generality,
restrict to the right-moving modes $X^\mu(\sigma^-)$;
an essentially identical treatment holds
for left-moving modes $X^\mu(\sigma^+)$,
with the replacement $\sigma^- \rightarrow \sigma^+$.
Right-moving solutions to the wave equation~(\ref{eqmot})
subject to the periodic boundary conditions~(\ref{bcs}) are
\begin{equation}
\label{Xmu}
  X^\mu(\sigma^-)
  =
  x^\mu
  +
  \ls
  \biggl(
  p^\mu \sigma^-
  +
  \im \sum_{m \neq 0}
  \frac{\alpha_m^\mu}{m} \ee^{-\im m \sigma^- /\ls}
  \biggr)
  \ ,
\end{equation}
where the summation is over integral $m = -\infty$ to $+\infty$
omitting $m = 0$,
and
\begin{equation}
\label{a0kl}
  \ls p^\mu
  \equiv
  \alpha_0^\mu
  \equiv
  k^\mu - l^\mu
  \ .
\end{equation}
For left-moving solutions, the sign of the winding numbers is flipped,
$- l^\mu \rightarrow + l^\mu$.
With the gauge choice~(\ref{hflat}) of a conformally flat worldsheet metric
$h_{\alpha\beta}$,
the momentum $P_{\mu}(\sigma^{-})$
conjugate to the coordinate $X^{\mu}(\sigma^{-})$ is,
from equation~(\ref{momentumflat}) with
$\sqrt{-\eta} \eta^{{\tau}\sigma^{-}} = -1$,
\begin{equation}
\label{Pmu}
  P_{\mu}(\sigma^{-})
  \equiv
  P^{\tau}{}_{\mu}
  =
  -T \sqrt{-\eta} \eta^{{\tau}\sigma^{-}} g_{\mu\nu}
  \frac{\partial X^{\nu}}{\partial \sigma^{-}}
  =
  T g_{\mu\nu}
  \frac{\partial X^{\nu}}{\partial \sigma^{-}}
  =
  T
  \sum_{m = -\infty}^\infty
  \alpha_{{\mu},m} \ee^{-\im m \sigma^{-} /\ls}
  \ .
\end{equation}
%Classically, the reality of the coordinates $X^\mu$ requires that
%$x^\mu$ and $p^\mu$ are real,
%and that $\alpha_{\pm m}^\mu$ are complex conjugates of each other,
%\begin{equation}
%\label{areal}
%  \alpha_{-m}^\mu = (\alpha_m^\mu)^\ast
%  \quad
%  (m \geq 1)
%  \ .
%\end{equation}
%The derivatives of $X^\mu(\sigma^-)$ are
%\begin{equation}
%\label{dXmu}
%  \left. \partial_\tau X^\mu \right\rvert_\sigma
%  =
%  \left. -\partial_\sigma X^\mu \right\rvert_\tau
%  =
%  \partial_- X^\mu
%  =
%  \sum_{m=-\infty}^\infty \! \alpha_m^\mu \ee^{-\im m \sigma^- /\ls}
%  \ ,
%\end{equation}
%where $\partial_\pm \equiv \partial/\partial\sigma^\pm$.

With respect to the complex coordinates $\{ z , \zc \}$ defined by
equations~(\ref{z}),
the expansion~(\ref{Xmu}) of the right-moving $X^\mu$ is
\begin{equation}
\label{Xmuz}
  X^\mu
  =
  x^\mu
  +
  \im \ls
  \biggl(
  \ls p^\mu \ln z
  +
  \sum_{m \neq 0}
  \frac{\alpha_m^\mu}{m} z^m
  \biggr)
  \ ,
\end{equation}
%and its derivative is
%\begin{equation}
%\label{dXmuz}
%  \partial_\tau X^\mu
%  =
%  -\frac{\im}{\ls} \frac{\partial X^\mu}{\partial\ln z}
%  =
%  \sum_{m=-\infty}^\infty \! \alpha_m^\mu z^m
%  \ .
%\end{equation}
and its conjugate momentum is
\begin{equation}
\label{Pmuz}
  P_\mu
  =
  \frac{T}{\im \ls} g_{\mu\nu} \frac{\partial X^\nu}{\partial\ln z}
  =
  T
  \sum_{m=-\infty}^\infty \! \alpha_{\mu,m} z^m
  \ .
\end{equation}

The expressions~(\ref{Xmuz}) and~(\ref{Pmuz}) for the coordinates and their
conjugate momenta are for the 14 flat coordinates of the bosonic torus.
What about the 10 transverse coordinates of the fermionic D-brane?
For open strings, the wave equation~(\ref{eqmotz})
has right-moving solutions in which all the transverse coordinates
are functions $X^\mu(z)$ only of the complex variable $z$,
because then $\partial_{\zc} X^\mu$ vanishes identically for all $\mu$.
%The D-brane is a complex five-fold,
%with a complex structure~(\ref{II})
%generated by the colour pseudoscalar $I_{rgb}$.
%Thus the 10 real coordinates $X^\mu$ of the D-brane can be
%written as 5 complex coordinates $Z^\mu$,
%and any set of complex differentiable functions $Z^\mu(z)$ of $z$
%will satisfy the wave equation~(\ref{eqmotz}).
Assume then that the 10 coordinates $X^\mu$ of the D-brane also satisfy the
expansion~(\ref{Xmuz}) and its conjugate momentum~(\ref{Pmuz}).
Such an assumption appears to be necessary to ensure
that the relation~(\ref{dL0}),
valid for flat coordinates but not necessarily in general,
remains intact, so that the standard renormalization carries through.
%The 10 coordinates of the endpoints of the open string on the D-brane,
%like those on the 14~torus,
%satisfy Neumann boundary conditions, $P^\sigma{}_\mu = 0$.
%The boundary condition on the longitudinal coordinate $X^{11}$
%is Dirichlet, $\delta X^{11} = 0$,
%but oscillations in the longitudinal direction correspond to
%physical oscillations of the D-brane, not of the string.

\subsection{Quantization}
\label{quant-sec}

%At this point one sprinkles fairy dust in the air, and proceeds to quantize
Quantization proceeds
by choosing a timelike time coordinate, here $\tau$,
and imposing canonical commutation relations between
the transverse coordinates $X^\mu$
and the time component $P_\mu \equiv P^\tau{}_\mu$ of their conjugate momenta.
%The classical bosonic Poisson brackets of two functions
%$f(X^\mu,P^\tau{}_\nu)$ and $g(X^\mu,P^\tau{}_\nu)$
%of coordinates $X^\mu$ and momenta $P^\tau{}_\nu$ are defined by
%\begin{equation}
%  [ f , g ]_\tau
%  \equiv
%  \frac{\partial f}{\partial X^\mu}
%  \frac{\partial g}{\partial P^\tau{}_\mu}
%  -
%  \frac{\partial f}{\partial P^\tau{}_\mu}
%  \frac{\partial g}{\partial X^\mu}
%\end{equation}
%implicitly summed over $\mu$.
%Equal time Poisson brackets
%of the coordinates $X^\mu$ and momenta $P^\tau{}_\nu$ themselves satisfy
%$[ X^\mu , P^\tau{}_\nu ]_\tau = \delta^\mu_\nu$.
%(First) quantization proceeds by reinterpreting the coordinates
%and momenta as operators,
%and replacing the replacing their Poisson brackets
%by $\im$ times their commutator,
%$[f,g]_\tau \rightarrow \im [f,g]$.
%The time and longitudinal coordinates $X^0$ and $X^{11}$
%do not need to be quantized,
%because their degrees of freedom have been eliminated
%by the gauge transformation~(\ref{Xts}).
Imposing equal-time $\tau$ canonical commutation rules between the
24 transverse coordinates $X^\mu$ and their conjugate momenta $P_\mu$ gives
\begin{subequations}
\label{qXXPPXP}
\begin{align}
\label{qXXPP}
  [ X^\mu (\tau,\sigma^\prime) , X^\nu (\tau,\sigma) ]
  &=
  [ P_\mu (\tau,\sigma^\prime) , P_\nu (\tau,\sigma) ]
  =
  0
  \ ,
\\
\label{qXP}
  [ X^\mu (\tau,\sigma^\prime) , P_\nu (\tau,\sigma) ]
  &=
  \im \delta^\mu_\nu \delta(\sigma^\prime-\sigma)
  %=
  %\frac{\im \delta^\mu_\nu a}{2\pi \ls}
  %\sum_{m = -\infty}^{+\infty} \ee^{\im m ( \sigma^\prime - \sigma ) /\ls}
  \ .
\end{align}
\end{subequations}
Equivalently, with respect to complex coordinates $\{ z , \zc \}$,
\begin{subequations}
\label{qXXPPXPz}
\begin{align}
\label{qXXPPz}
  [ X^{\mu} (\tau,z^\prime) , X^{\nu} (\tau,z) ]
  &=
  [ P_{\mu} (\tau,z^\prime) , P_{\nu} (\tau,z) ]
  =
  0
  \ ,
\\
\label{qXPz}
  [ X^{\mu} (\tau,z^\prime) , P_{\nu} (\tau,z) ]
  &=
  \frac{\delta^{\mu}_{\nu}}{\ls}
  \delta\bigl(\ln(z^\prime/z)\bigr)
  \ .
\end{align}
\end{subequations}

The commutation rules~(\ref{qXXPPXP}) are fine in flat spacetime,
but they are problematic in the curved spacetime of the D-brane,
because although differentials $\dd X^\mu$ are coordinate tensors,
the coordinates $X^\mu$ themselves are not,
therefore the equations are not tensorial.
The problem can be evaded by invoking the principle of equivalence to choose
the coordinates $X^\mu$ to be locally Euclidean at the position
$\{ \tau , \sigma \}$ of the delta-function.
Locally Euclidean coordinates suffice because only $X^\mu$ and its first
derivative, not higher derivatives, appear in equations~(\ref{qXXPPXP}).

The Fourier expansions of the Dirac delta-functions
in equations~(\ref{qXP}) or~(\ref{qXPz}) are
\begin{equation}
\label{diracs}
  \delta(\sigma^\prime - \sigma)
  =
  \frac{1}{2\pi \ls}
  \sum_{m = -\infty}^{+\infty} \ee^{\im m ( \sigma^\prime - \sigma ) /\ls}
  \ ,
\end{equation}
and
\begin{equation}
\label{diracz}
  \delta\bigl(\ln(z^\prime/z)\bigr)
  =
  \frac{1}{2\pi \im}
  \sum_{m = -\infty}^{+\infty} (z^\prime/z)^m
  \ .
\end{equation}
Equation~(\ref{diracz}) is an identity valid in the complex plane
regardless of any assumption about the flatness of spacetime.

Inserting the coordinates~(\ref{Xmuz}) and their conjugate momenta~(\ref{Pmuz})
into the canonical commutation rules~(\ref{qXP}),
%and figuring out which commutators do not vanish by integrating
%around a small loop enclosing the singularity at $\sigma{-}\sigma^\prime = 0$
%and using the result that the integral around a loop circling
%the origin $z = 0$ satisfies
%\begin{equation}
%  \oint z^m \frac{\dd z}{z}
%  =
%  \left\{
%  \begin{array}{ll}
%  2\pi \im & m = 0
%  \\
%  0 & m \neq 0
%  \end{array}
%  \right.
%  \ ,
%\end{equation}
yields non-vanishing commutators
\begin{subequations}
\label{qxpaa}
\begin{align}
\label{qxp}
  [ x^\mu , p_\nu ]
  &=
  \frac{\im \delta^\mu_\nu}{2\pi \ls^2 T}
  \ ,
  \\
      \label{qaa}
  [ \alpha_m^\mu , \alpha_{\nu,-n} ]
  %=
  %[ \alpha_m^\mu , \alpha_{\nu,n}^{\dagger} ]
  &=
  \frac{\delta^\mu_\nu}{2\pi \ls^2 T}
  m \delta_{mn}
  \ \,
  ( m \geq 1 )
  \ ,
\end{align}
\end{subequations}
with all other commutators vanishing.
The commutators~(\ref{qxpaa}) determine that
the fundamental string length scale $\ls$
is related to the string tension $T$ by
\begin{equation}
\label{ls2T}
  2\pi \ls^2 T = 1
  \ .
\end{equation}
If the Kaluza-Klein operators $\alpha_m^\mu$ are suitably scaled,
\begin{equation}
  a_m^\mu
  \equiv
  \sqrt{\frac{2\pi \ls^2 T}{m}}
  \alpha_m^\mu
  \ , \quad
  a_m^{\mu \dagger}
  \equiv
  \sqrt{\frac{2\pi \ls^2 T}{m}}
  \alpha_{-m}^\mu
  \ ,
\end{equation}
they define an algebra of destruction and creation operators,
\begin{equation}
  [ a_m^\mu , a_{\nu,n}^\dagger ]
  =
  \delta^\mu_\nu
  \delta_{mn}
  \ \,
  ( m \geq 1 )
  \ .
\end{equation}
In terms of the destruction and creation operators
$a_m^\mu$ and $a_m^{\mu \dagger}$,
the oscillator contribution to
the coordinates~(\ref{Xmuz}) and momenta~(\ref{Pmuz}) are
\begin{subequations}
\label{XPmua}
\begin{align}
\label{Xmua}
  X^\mu(\textrm{oscillators})
  &=
  \frac{\im \ls}{\sqrt{2\pi \ls^2 T}}
  \sum_{m = 1}^\infty
  \frac{1}{\sqrt{m}}
  \left(
  a_m^\mu z^m
  -
  a_m^{\mu \dagger} z^{-m}
  \right)
  \ ,
\\
\label{Pmua}
  P^\mu(\textrm{oscillators})
  &=
  \frac{T}{\sqrt{2\pi \ls^2 T}}
  \sum_{m = 1}^\infty
  \sqrt{m}
  \left(
  a_m^\mu z^m
  +
  a_m^{\mu \dagger} z^{-m}
  \right)
  \ .
\end{align}
\end{subequations}

The momenta $p^\mu$ of the 14~torus depend on both the momenta $k^\mu$
and the winding numbers $l^\mu$, equation~(\ref{a0kl}),
but they satisfy only one commutation rule~(\ref{qxp}).
Are states with the same $p^\mu$ but different $k^\mu$ and $l^\mu$ different?
No.
Although geometrically momenta and winding states are different,
quantum mechanically they yield dual descriptions of the same state.
The redundancy of descriptions is similar to the redundancy in choosing
basis vectors to describe the same vector.
In what follows, states are described by their momenta $k^\mu$,
the winding number $l^\mu$ being set to zero,
so that equation~(\ref{a0kl}) becomes
\begin{equation}
\label{a0k}
  \ls p^\mu
  =
  \alpha_0^\mu
  =
  k^\mu
  \ .
\end{equation}

%In quantum field theory,
%$\alpha_m^\mu$ for $m \geq 1$ is interpreted as a destruction operator,
%and $\alpha_{-m}^\mu = \alpha_m^{\mu\dagger}$
%as the corresponding creation operator.
%If the operators $\alpha_{\pm m}^\mu$ are suitably scaled,
%%\begin{equation}
%%\label{a0}
%%  a_0^\mu
%%  \equiv
%%  \sqrt{\pi \ls^2 T}
%%  ( x^\mu + \im p^\mu )
%%  \ , \ \ 
%%  a_0^{\mu\dagger}
%%  \equiv
%%  \sqrt{\pi \ls^2 T}
%%  ( x^\mu - \im p^\mu )
%%  \ ,
%%\end{equation}
%\begin{equation}
%\label{a}
%  \begin{array}{r}
%  \displaystyle
%  a_m^\mu
%  \equiv
%  %\sqrt{2\pi \ls^2 T}
%  \frac{\alpha_m^\mu}{\sqrt{m}}
%  \\[2ex]
%  \displaystyle
%  a_{-m}^\mu
%  \equiv
%  a_m^{\mu\dagger}
%  \equiv
%  %\sqrt{2\pi \ls^2 T}
%  \frac{\alpha_m^{\mu\dagger}}{\sqrt{m}}
%  \end{array}
%  \quad
%  ( m \geq 1 )
%  \ ,
%\end{equation}
%then the commutators of the scaled operators $a_m^\mu$ and $a_m^{\mu\dagger}$
%look like those of simple harmonic oscillators,
%with positive $m$ being destruction operators,
%and negative $m$ the corresponding creation operators,
%\begin{equation}
%  [ a_m^\mu , a_n^{\nu\dagger} ] = \delta^{\mu\nu} \delta_{mn}
%  \ .
%\end{equation}

The single-particle eigenstates of the open string are characterized
by two sets of integral quantum numbers,
the momenta $k_i$ in $k^\mu = \sum_i k_i \edual^\mu_i$,
with $i$ running over the 14 dual directions $\bedual_i$ on the torus,
and the Kaluza-Klein level $m$
along one of the 24 transverse directions $X^\mu$.

The zero-particle state, the ground or vacuum state, can be labelled
\begin{equation}
\label{groundstate}
  | 0 \rangle
  \ .
\end{equation}
A single-particle state of momentum
$k^\mu = \sum_i k_i \edual^\mu_i$
with nonzero integral
$k_i = \{ k_1 , ... , k_7 , 0, ... , 0 \}$
or
$k_i = \{ 0 , ... , 0 , k_8 , ... , k_{14} \}$
on either the first 7 or else the last 7 entries
(either $\SU(8)_R$ or $\SU(8)_L$)
can be labelled
\begin{equation}
\label{kmustate}
  | k^\mu \rangle
  \ .
\end{equation}
%The spin $s = \pm 1$ is determined by $k_i$.
%if desired, the spin could be added as a decoration to the state,
%but no such notation is needed here.
%A single-particle state of Kaluza-Klein level $m$ along the direction $\mu$
%can be labelled
%\begin{equation}
%\label{mmustate}
%  | m^\mu \rangle
%  \ .
%\end{equation}
%Again the spin $s = \pm 1$ is determined by $m^\mu$.
The Kaluza-Klein destruction operators $a_m^\mu$ for $m \geq 1$
annihilate the vacuum state,
\begin{equation}
\label{avacp}
  a_m^\mu | 0 \rangle
  =
  0
  \quad (m \geq 1)
  \ .
\end{equation}
The Kaluza-Klein creation operators $a_m^{\mu\dagger}$ for $m \geq 1$
acting on the vacuum state yield the single-particle state $m^\mu$
along the direction $\mu$,
\begin{equation}
\label{avacm}
  a_m^{\mu \dagger} | 0 \rangle
  =
  | m^\mu \rangle
  \quad (m \geq 1)
  \ .
\end{equation}
There are also multi-particle product states.

%The holomorphicity of each mode guarantees that the eigenstate is
%the same regardless of position on the manifold.

\subsection{Constraints}

Units are $2\pi \ls^2 T = 1$, equation~(\ref{ls2T}),
for the remainder of this paper.

The gauge condition~(\ref{hflat}) that the worldsheet metric $h_{\alpha\beta}$
is conformally flat imposes that the transverse components
$h_{++}$ and $h_{--}$ of the worldsheet metric must vanish,
\begin{subequations}
\label{hpm}
\begin{align}
  h_{++}
  &=
  g_{\mu\nu} \partial_+ X^\mu \partial_+ X^\nu
  =
  0
  \ ,
\\
  h_{--}
  &=
  g_{\mu\nu} \partial_- X^\mu \partial_- X^\nu
  =
  0
  \ .
\end{align}
\end{subequations}
In quantum field theory, the gauge conditions~(\ref{hpm}) translate into
constraints that physical states must satisfy,
analogous to the Ward-Takashi identities of quantum electrodynamics,
e.g.\ \cite[p.~238]{Peskin:1995},
which are a consequence of electromagnetic gauge invariance.

The constraints~(\ref{hpm}) are written in a generally covariant form
that is valid in a curved spacetime, not just in flat spacetime.
But, as remarked in the comments following them,
the commutation relations~(\ref{qXXPPXP}) for the 24 transverse coordinates
$X^\mu$ are valid only provided that the coordinates are chosen to be locally
flat, as allowed by the principle of equivalence,
with Euclidean metric $g_{\mu\nu} = \delta_{\mu\nu}$
at the location of the delta-function.
Since the arguments below, notably the renormalization condition~(\ref{dL0}),
depend on the commutation relations,
the coordinates must be taken to be locally flat,
even though the global spacetime of the 10 dimensions of the D-brane
need not be flat.

The holonomy group of the D-brane is a subgroup of the internal gauge group,
\S5 of Paper~I \cite{Hamilton:2026a},
which does not involve any Lorentz transformations of the 3+1 large spacetime
dimensions, so the D-brane at a point in 3+1 spacetime dimensions
is oriented in the same preferred spacetime frame, with $t$-bit up,
throughout its 10~dimensional extent.
The 14 torus is aligned with the D-brane,
transforming under the same internal group of symmetries.
Consequently the metric of the 25+1 dimensions is locally a direct product
of the metric in the 24 internal and 1+1 time+longitudinal dimensions.
Without loss of generality,
the time and longitudinal coordinates can be taken to be locally flat,
with a Minkowski metric.
In all, in a locally flat frame at the location of the delta-function
of the commutation relations~(\ref{qXXPPXP}),
the spacetime metric is Minkowski,
\begin{equation}
  g_{\mu\nu} = \eta_{\mu\nu}
  \ .
\end{equation}

For right-movers $X^\mu(\sigma^-)$,
$h_{++}$ vanishes identically,
while $h_{--}$ is
\begin{equation}
\label{hmm}
  h_{--}
  %=
  %2
  %\sum_{m=-\infty}^\infty
  %L_m
  %\ee^{-\im m \sigma^- /L}
  =
  2
  \sum_{m=-\infty}^\infty
  L_m
  z^m
  \ ,
\end{equation}
where $L_m$ are the so-called Virasoro operators
\begin{equation}
\label{Lm}
  L_m
  \equiv
  \tfrac{1}{2}
  \eta_{\mu\nu}
  \sum_{n=-\infty}^\infty
  \alpha_{m-n}^\mu \alpha_n^\nu
  \ .
\end{equation}

%The Virasoro operator $L_0$ includes a contribution with $n = 0$
%from the time and longitudinal coordinates $\mu,\nu = 0,11$.
%Physically, this contribution represents the momentum squared
%associated with the free motion of the string through the large
%spacetime dimensions, equation~(\ref{L0ts}).

In quantum field theory,
the value of a product of non-commuting operators
depends on the order of the operators.
Among the Virasoro operators
only $L_0$ is affected by the order of operators,
because commutators $[\alpha_{m-n}^\mu , \alpha_n^\nu]$ in equation~(\ref{Lm})
vanish unless $m = 0$.
The normal-ordered operator ${:}L_0{:}$
(put all creation operators first) is
\begin{equation}
\label{L0norm}
  {:}L_0{:}
  \equiv
  %2\pi \ls^2 T
  \eta_{\mu\nu}
  \biggl(
  \frac{1}{2} \alpha_0^\mu \alpha_0^\nu
  +
  \sum_{n=1}^\infty
  \alpha_{-n}^\mu \alpha_n^\nu
  \biggr)
  \ .
\end{equation}
The relation between the operator $L_0$ defined by equation~(\ref{Lm})
and the normal-ordered operator ${:}L_0{:}$ is a sum over
commutators~(\ref{qaa}) of Kaluza-Klein modes $\alpha_n^\mu$, $n \neq 0$,
\begin{equation}
\label{dL0}
  L_0 - {:}L_0{:}
  =
  %\pi \ls^2 T
  \frac{\delta_\mu^\nu}{2}
  \sum_{n=1}^\infty
  [ \alpha_{-n}^\mu , \alpha_{\nu,n} ]
  =
  \frac{\delta_\mu^\mu}{2}
  \sum_{n=1}^\infty
  n
  =
  -
  \frac{D}{24}
  \ ,
\end{equation}
where $\delta_\mu^\mu = D = 24$ is the number of transverse dimensions,
and where zeta-function regularization
$\sum_{n=1}^\infty n = \zeta(-1) = -\frac{1}{12}$
has been invoked.
Notice that it is essential to include in equation~(\ref{dL0})
commutators $[ \alpha_{-n}^\mu , \alpha_{n}^\nu ]$, equations~(\ref{qaa}),
from all 24 transverse coordinates,
including not only the 14 flat coordinates of the bosonic torus
but also the 10 nonflat coordinates of the fermionic D-brane.

The further condition that there exist massless gauge bosons of non-vanishing
charge, as in equation~(\ref{massless}) below, then imposes the condition
that the right hand side of equation~(\ref{dL0}) should equal $-1$, thus
\begin{equation}
\label{L0}
  L_0
  =
  {:}L_0{:} - 1
  \ .
\end{equation}
This in turn enforces that the number $D$ of transverse dimensions
should be 24, hence that the total number of dimensions be 26.

Classically,
the vanishing of $h_{--}$ requires that all the Virasoro operators vanish,
$L_m = 0$ for all $m$.
In quantum field theory, this translates to the condition
that all positive frequency Virasoro operators $L_m$
annihilate all physical in-states $| \phi \rangle$,
and all negative frequency Virasoro operators $L_{-m}$
annihilate all physical out-states $\langle \phi |$,
\begin{equation}
\label{Lphi}
  \langle \phi | L_{-m}
  =
  L_m | \phi \rangle
  =
  0
  \quad
  m \geq 0
  \ .
\end{equation}
The quantum Virasoro operators $L_m$ must satisfy a consistent commutator
algebra, and that algebra must ensure that there is no conformal anomaly,
meaning that classical conformal invariance
must be preserved under quantization.
The derivation of this algebra, and the proof of conformal invariance,
can be found for example starting on page~79
of \cite{Green:1987a},
who describe it on page~80 as ``surprisingly tricky.''
The bottom line is that the conditions~(\ref{dL0}), (\ref{L0}),
and~(\ref{Lphi}) are indeed consistent.

\subsection{Mass squared}
\label{mass2open-sec}

The expression~(\ref{L0norm}) for ${:}L_0{:}$ can be written as a sum
of four parts.
The first part is a sum over the time and longitudinal coordinates
$\mu = 0$ and 11,
which gives the mass-squared operator $m^2$,
\begin{equation}
\label{L0ts}
  \tfrac{1}{2} \!
  \sum_{\mu,\nu = 0,11} \!
  \eta_{\mu\nu} \alpha_0^\mu \alpha_0^\nu
  =
  \tfrac{1}{2} \ls^2 p_\mu p^\mu
  =
  - \tfrac{1}{2} \ls^2 m^2
  \ .
\end{equation}

The second part of ${:}L_0{:}$
is a sum over the momenta of the 10~coordinates of the D-brane,
\begin{equation}
\label{L010}
  \tfrac{1}{2} \!
  \sum_{\mu,\nu = 1, ..., 10} \!
  \delta_{\mu\nu} \alpha_0^\mu \alpha_0^\nu
  =
  \tfrac{1}{2} \ls^2 p_\mu p^\mu
  \ .
\end{equation}
There is probably no flat component on the D-brane that could
support non-vanishing momenta.
The weak factor of the D-brane
is flat after electroweak symmetry breaking
to the present-day gauge group $\U(1)_Q \times \SU(3)_c$,
but the weak symmetry by that time is broken to the electromagnetic
symmetry $\U(1)_Q$,
which is a Kaluza-Klein mode.
If so, then the only option is $p^\mu = 0$, corresponding to zero excitation.
The D-brane does however admit bosonic Kaluza-Klein excitations,
equation~(\ref{L0N}).

The third part of ${:}L_0{:}$ is a sum over the momenta of the 14~coordinates
of the torus,
for which $\alpha_0^\mu = k^\mu$, equation~(\ref{a0k}),
and $k^\mu$ is given as an integral linear combination of dual vectors
$\edual^\mu_i$ by equation~(\ref{kmulmu}),
\begin{equation}
\label{L014}
  \tfrac{1}{2}
  \sum_{\mu,\nu = 13 , ... , 26}
  \delta_{\mu\nu} \alpha_0^\mu \alpha_0^\nu
  =
  \tfrac{1}{2} k_\mu k^\mu
%\\
%  &=
%  \tfrac{1}{2}
%  \sum_{\mu,\nu = 13 , ... , 26}
%  \delta_{\mu\nu} k^\mu k^\nu
%\\
%  &=
%  \tfrac{1}{2}
%  \sum_{\mu,\nu = 13 , ... , 26}
%  \delta_{\mu\nu} \sum_{ij} k_i k_j \edual^\mu_i \edual^\nu_j
%\\
%  &=
%  \tfrac{1}{2}
%  \sum_{ij} k_i k_j \bedual_i \cdot \bedual_j
  \ .
\end{equation}
%where $\bk \equiv \sum_i k_i \bedual_i$.
%AMBIGUOUS
%and the scalar products of $\bedual_i$ are Euclidean.
%The scalar product can also be written in terms of
%$\bk \equiv \sum_i k_i \bedual_i$ as
%\begin{equation}
%  \tfrac{1}{2}
%  k_\mu k^\mu
%  =
%  \tfrac{1}{2}
%  \bk \cdot \bk
%  =
%  \tfrac{1}{2}
%  \sum_i k_i k_j \bedual_i \cdot \bedual_j
%  = 
%  \sum_{ij}
%  C^{-1}_{ij} 
%  k_i k_j 
%  \ ,
%\end{equation}
%which holds because $\bedual_i \cdot \bedual_j = C_{ij}$.

The fourth part of ${:}L_0{:}$ is a sum over the Kaluza-Klein modes,
which defines the number operator $N$,
\begin{equation}
\label{L0N}
  \delta_{\mu\nu}
  \sum_{n=1}^\infty
  \alpha_{-n}^\mu \alpha_n^\nu
  \equiv
  N
  \ ,
\end{equation}
which, by the commutation rules~(\ref{qaa}),
counts the level $m$ of any Kaluza-Klein state,
\begin{equation}
   N | m^\mu \rangle
   =
   m | m^\mu \rangle
   \ .
\end{equation}
$N$ is additive over products of states.
The Kaluza-Klein modes include the 10 modes of the D-brane
and the 14 modes of the bosonic torus.

Setting the D-brane part~(\ref{L010}) to zero,
and putting the other three parts~(\ref{L0ts}), (\ref{L014}), and~(\ref{L0N})
of ${:}L_0{:}$ together into $L_0$, equation~(\ref{L0}), gives
\begin{equation}
\label{msq}
  L_0
  =
  - \tfrac{1}{2} \ls^2 m^2
  +
  \tfrac{1}{2} k_\mu k^\mu
  +
  N
  -
  1
  \ ,
\end{equation}
which must equal zero acting on any physical state.
Given any physical state $| \phi \rangle$,
the vanishing of~(\ref{msq}) implies the mass squared $m_\phi^2$ of the state,
\begin{equation}
\label{mphisq}
  \tfrac{1}{2} \ls^2 m_\phi^2
  =
  \tfrac{1}{2} k_\mu k^\mu
  +
  N
  -
  1
  \ .
\end{equation}

\subsection{Open-string tachyon}
\label{tachyono-sec}

The ground, or vacuum, state $| 0 \rangle$ of the open string is the
state in which all string quantum numbers are zero.
The mass squared of the vacuum state is negative,
\begin{equation}
\label{tachyono}
  \tfrac{1}{2} \ls^2 m^2
  =
  -1
  \ ,
\end{equation}
which is the familiar result that the ground state of the bosonic string
is tachyonic.

Paper~I \cite{Hamilton:2026a} argued that
the open-string tachyon should be identified with the Higgs field,
which is similarly tachyonic in its ground state
where all components of the Higgs multiplet vanish.

\subsection{Massless spin~1 states}
\label{massless1-sec}

Massless gauge bosons on the 14~torus appear at the first excited level,
which include 14 Kaluza-Klein modes $| 1^\mu \rangle$ of level $m = 1$,
and momentum modes on the 14~torus with minimal values $k_\mu k^\mu = 2$,
\begin{equation}
\label{gaugebos}
  | 1^\mu \rangle
  \quad \mbox{or} \quad
  | k^\mu \rangle
  \ .
\end{equation}
The minimal value $k_\mu k^\mu = 2$ is attained
by any of the simple roots of the Lie algebra of the gauge group
\cite[eq.~(58)]{Hamilton:2026a},
which constitute nearest-neighbour pairs on the lattice.
For any of these modes, the mass squared is
\begin{equation}
\label{massless}
  \tfrac{1}{2} \ls^2 m^2
  =
  0
  \ ,
\end{equation}
that is, the gauge bosons are massless.

%The massless gauge bosons divide into right-handed (holomorphic)
%and left-handed (antiholomorphic) gauge bosons
%belonging respectively to $\SU(8)_R$ and $\SU(8)_L$,
%\begin{subequations}
%\begin{align}
%\label{gaugebosRL}
%  | 1_R^\mu \rangle
%  \quad \mbox{or} \quad
%  | k_R^\mu \rangle
%  \ ,
%\\
%  | 1_L^\mu \rangle
%  \quad \mbox{or} \quad
%  | k_L^\mu \rangle
%  \ .
%\end{align}
%\end{subequations}

The spin of any fermionic or bosonic eigenstate is
(after grand symmetry breaking)
the eigenvalue of $\tfrac{1}{2} \varkappa_{rgb}$.
The $\SU(8)_R$ factor transforms right-handed fermions
$\psi_\Upup$ into each other,
and their left-handed antifermion partners
$\bar{\psi}_\Updown$ into each other,
and the corresponding massless gauge bosons have spin $+1$ and $-1$.
Similarly the $\SU(8)_L$ factor transforms left-handed fermions
$\psi_\Downup$ into each other,
and their right-handed antifermion partners
$\bar{\psi}_\Downdown$ into each other,
and the corresponding massless gauge bosons similarly have spin $+1$ and $-1$.
%The conjugate massless gauge antibosons (flip all bits except the $t$-bit)
%have opposite spin.

The group $\SU(n{+}1)$ has rank $n$.
The $n = 7$ Kaluza-Klein modes of each $\SU(8)$ factor
combine with the $n(n{+}1) = 56$
minimal momentum modes to fill out the dimension $n(n{+}2) = 63$
adjoint representation of the group.

There are also 10 massless bosons associated with level one
Kaluza-Klein modes $| 1^\mu \rangle$ on the D-brane.
Like the 14 Kaluza-Klein modes of the 14~torus,
the 10 Kaluza-Klein modes of the D-brane are chargeless.
Like other modes,
the 10 Kaluza-Klein modes divide into 2 sets, of 5 modes each,
right-moving holomorphic and left-moving antiholomorphic modes.
Like the modes of $\SU(8)_R$ and $\SU(8)_L$, \S\ref{holo-sec},
the 2 sets of modes have opposite weak chirality $R$ and $L$.
The Kaluza-Klein modes of both the 14~torus and the D-brane must exist,
to fill out the 24 transverse dimensions of 26~dimensional bosonic
string theory, to ensure that the renormalization~(\ref{dL0}) carries through.
Of course, only one mode at a time is excited in a massless boson.

%WRONG
%\subsection{Massive spin 1 states}
%
%There are also massive string states
%$| k_i \rangle$
%with non-minimal momenta $\bk \equiv \sum_i k_i \bedual_i$,
%and $| m^\mu \rangle$
%with Kaluza-Klein level $m \geq 2$,
%which describe massive spin~1 gauge bosons.
%A massive particle should have not only two transverse polarizations,
%but also a longitudinal polarization.
%
%In its rest frame,
%a massive particle must remain the same under a spatial rotation.
%Thus a massive gauge boson must be an equal linear combination
%of a spin-up massless gauge boson
%$\{ \bepsilon_i , \bepsilon_{\bar{b}} \} \spinordot$
%and its all-bit-flip spin-down partner of the same charge
%and $\Cl(11,1)$ chirality
%$\{ \bepsilon_{\bar{a}} , \bepsilon_{b} \} \spinordot$
%(an arbitrary phase between the two components can be eliminated
%by a transverse spatial rotation),
%\begin{equation}
%  \frac{\{ \bepsilon_i , \bepsilon_{\bar{b}} \} \spinordot
%  +
%  \{ \bepsilon_{\bar{a}} , \bepsilon_{b} \} \spinordot}{\sqrt{2}}
%  \ .
%\end{equation}
%Rotated spatially, the massive boson remains the same equal
%linear combination of spin-up and spin-down with respect to the rotated axis.
%The massive gauge boson has no definite spin,
%but measured along any axis it will have spin~1,
%up or down with equal probability.
%Boosted into a moving frame,
%one or other of the spin-up and spin-down components will dominate.

\subsection{Unimodular invariance}
\label{unimodular-sec}

Tree-level scattering of open bosonic strings is described
by the Veneziano \cite{Veneziano:1968} amplitude,
which famously shows no ultraviolet divergence,
but rather falls off exponentially at energies above the string scale,
as reviewed by \cite[Ch.~1]{Green:1987a}.

As recounted by \cite[\S6]{Gross:1986},
one-loop amplitudes for open bosonic string theory were calculated
already in the early days of string theory
\cite{Neveu:1970,Shapiro:1972,Shapiro:1975,Scherk:1975,Ademollo:1975}.
A modern reference is \cite{Gerken:2019}.
Remarkably,
the one-loop open-string amplitude showed no ultraviolet divergence,
but instead contained an infrared divergence
associated with the absorption or emission of
a massless, spin~0 particle, the dilaton.
\cite{Gross:1986} explain that, physically,
the worldsheet diagram of the one-loop scattering of open strings
is topologically equivalent to tree-level scattering with a puncture that,
in the limit where it narrows to a pinprick,
describes absorption/emission of a closed-string dilaton.

At tree level,
it suffices to specify the in- and out-states of open strings
using the ``old covariant'' approach described in \S\ref{stringeqmot-sec},
which involves using reparametrization invariance of the string coordinates
$\{\tau,\sigma\}$
to fix the gauge of the worldsheet metric $h_{\alpha\beta}$
to be conformally flat.
Left-moving (antiholomorphic) and right-moving (holomorphic) modes are
functions of the null coordinates
$\sigma^+ \equiv (\tau {+} \sigma)/\sqrt{2}$
and
$\sigma^- \equiv (\tau {-} \sigma)/\sqrt{2}$
respectively,
and are invariant under the duality transformation~(\ref{Tduality})
that swaps $\tau$ and $\pm\sigma$
and simultaneously swaps momentum and winding modes.

At one loop,
fixing the gauge in this ``old covariant'' fashion is not quite adequate,
because there are discrete transformations of the worldsheet metric
that cannot be reached by a continuous coordinate transformation.
A string with momentum $k^\mu = \sum_i k_i \edual^\mu_i$
and winding number $l^\mu = \sum_i l_i e^\mu_i$,
equations~(\ref{kmulmu}),
defines a subplane on the bosonic torus.
Regard the plane as a complex plane,
and abbreviate the momentum and winding directions $k^\mu$ and $l^\mu$ by
complex numbers $k$ and $l$ in that complex plane.
Their ratio defines the complex modular parameter $\zeta$,
\begin{equation}
\label{zmodular}
  \zeta
  \equiv \frac{k}{l}
  \ .
\end{equation}
Periodicity in the winding $l$ direction implies that
translating the lower and upper vertices of the momentum root $k$ by $l$
leaves the physics unchanged;
translating $k \rightarrow k{+}l$
while leaving the winding root $l$ unchanged
transforms the modular parameter by
$\zeta \rightarrow (k{+}l)/l = \zeta{+}1$.
Similarly, periodicity in the momentum $k$ direction implies that
translating the lower and upper vertices of the winding root $l$ by $-k$
leaves the physics unchanged;
translating $l \rightarrow l{-}k$
while leaving the winding root $k$ unchanged
transforms the modular parameter by
$\zeta \rightarrow k/(l{-}k) = \zeta/(1{-}\zeta)$.
The two transformations
$\zeta \rightarrow \zeta{+}1$ and $\zeta \rightarrow \zeta/(1{-}\zeta)$,
called the $A$-cycle and $B$-cycle \cite{Gerken:2019},
generate the discrete group of modular transformations
\begin{equation}
\label{modular}
  \zeta
  \rightarrow
  \frac{a \zeta + b}{c \zeta + d}
  \ , \quad
  a,b,c,d \in \mathbb{Z}
  \ , \quad
  ad = bc = 1
  \ .
\end{equation}
The modular group is isomorphic to the projective group
$\PSL(2,\mathbb{Z}) \equiv \SL(2,\mathbb{Z})/\mathbb{Z}_2$
of $2{\times}2$ integer matrices
$\begin{pmatrix}a & b \\ c & d\end{pmatrix}$
of unit determinant,
with matrices considered equal if they differ by an overall sign.
The $A$-cycle and $B$-cycle generators are
\begin{equation}
  \begin{pmatrix}1 & 1 \\ 0 & 1\end{pmatrix}
  \ , \quad
  \begin{pmatrix}1 & 0 \\ -1 & 1\end{pmatrix}
  \ .
\end{equation}
When amplitudes are calculated,
strings whose momentum $k$ and winding number $l$ differ by a modular
transformation~(\ref{modular}) are considered identical.
In practice, it suffices to calculate the amplitude
by integrating over a single fundamental domain of $\zeta$.
Most commonly, the fundamental domain is taken to be
\begin{equation}
  \left( \zeta \in [-\tfrac{1}{2},\tfrac{1}{2}] \right)
  \ \cap \ 
  \left( |\zeta| \geq 1 \right)
  \ .
\end{equation}

A necessary and sufficient condition for a bosonic lattice
to be modular invariant, that is,
to satisfy the modular symmetry~(\ref{modular}),
is for the lattice to be self-dual,
since this guarantees that the momentum and winding numbers $k_i$ and $l_i$
are always integral.
It follows that scattering amplitudes of open strings
on the $\SU(8)_R/\mathbb{Z}_8 \times \SU(8)_L/\mathbb{Z}_8$
bosonic torus are ultraviolet convergent to one-loop order.

\section{Closed strings}
\label{closed-sec}

The signature feature of string theory is that it carries spin~2 gravitons
encoded in uncharged closed strings.
When an open string self-intersects, a closed string can break off.
The closed string has no ends that terminate on the fermionic D-brane,
so the closed string carries no $yzrgb$ charge.
All gauge bosons carry energy-momentum,
and any open string should be able to generate gravitons.
Although the closed string has no ends on the D-brane,
a closed string can begin and end on the D-brane,
so excitations of the D-brane can also generate gravitons.

\subsection{Closed string solutions}

Whereas an open string is either right-moving (holomorphic)
or left-moving (antiholomorphic),
a closed string carries both right- and left-moving modes.
The right- and left-moving modes share the same center-of-mass spacetime
position $x^\mu$ and momentum $p^\mu$,
so the expansion of coordinates $X^\mu$ for the time and longitudinal indices
$\mu = 0$ and 11 is
\begin{equation}
\label{Xmuc}
  X^\mu(\tau,\sigma)
  =
  X^\mu(\sigma^-)
  +
  \Xc^\mu(\sigma^+)
  =
  x^\mu
  +
  \ls p^\mu \tau
  \quad
  ( \mu = 0 , 11 )
  \ ,
\end{equation}
where
\begin{equation}
  X^\mu(\sigma^-)
  =
  \tfrac{1}{2} ( x^\mu + \ls p^\mu \sigma^- )
  \ , \quad
  \Xc^\mu(\sigma^+)
  =
  \tfrac{1}{2} ( x^\mu + \ls p^\mu \sigma^+ )
  \ ,
\end{equation}
with derivatives
\begin{equation}
\label{dXmuc}
  \partial_- X^\mu(\sigma^-)
  =
  \partial_+ \Xc^\mu(\sigma^+)
  =
  \tfrac{1}{2} \ls p^\mu
  =
  \alpha_0^\mu
  \quad
  ( \mu = 0 , 11 )
  \ .
\end{equation}
Notice there is an extra factor of $\tfrac{1}{2}$ between $\ls p^\mu$ and
$\alpha_0^\mu$ compared to the relation~(\ref{a0kl}) for open strings.
The expansion of the 14 flat coordinates $X^\mu$ of the bosonic torus
takes the same form as before, equation~(\ref{Xmu}),
but now in addition to right-moving oscillators $\alpha_m^\mu$
there are also left-moving oscillators $\alphac_m^\mu$,
with a tilde to distinguish them from right-movers.
As \cite{Gross:1985a} emphasize,
the right- and left-moving momenta $p^\mu$ and $\pc^\mu$ of the 14~torus,
in contrast to the spacetime momenta,
can be treated as completely independent operators,
\begin{equation}
  \ls p^\mu = \alpha_0^\mu = k^\mu
  \ , \quad
  \ls \pc^\mu = \alphac_0^\mu = \kc^\mu
  \quad
  ( \mu = 13, ... , 26 )
  \ .
\end{equation}
Right-moving operators $\alpha_m^\mu$, $m \geq 0$,
annihilate all left-moving states,
and likewise
left-moving operators $\alphac_m^\mu$, $m \geq 0$,
annihilate all right-moving states.

%For the 10 nonflat coordinates of the D-brane,
%the string wave equation~(\ref{eqmotz}) mixes right- and left-moving modes,
%and the solutions are
%%functions $X^\mu(z,\zc)$ of both $z$ and $\zc$,
%not just sums of right- and left-moving modes.
%To proceed, set the 10 Kaluza-Klein modes on the D-brane to zero.

\subsection{Mass squared}
\label{mass2closed-sec}

The extra factor of $\tfrac{1}{2}$ between the spacetime momenta
$\ls p^\mu$ and $\alpha_0^\mu$ for closed strings, equation~(\ref{dXmuc}),
compared to that~(\ref{a0kl}) for open strings, implies that
the contribution to the normal-ordered Virasoro operator ${:}L_0{:}$
from the time and longitudinal coordinates $\mu = 0$ and 11 is,
in place of equation~(\ref{L0ts}) for open strings,
\begin{equation}
\label{L0c}
  \tfrac{1}{2} \!
  \sum_{\mu,\nu = 0,11} \!
  \eta_{\mu\nu} \alpha_0^\mu \alpha_0^\nu
  =
  \tfrac{1}{8} \ls^2 p_\mu p^\mu
  =
  - \tfrac{1}{8} \ls^2 m^2
  \ .
\end{equation}
The right-moving Virasoro operator $L_0$,
given for open strings by equation~(\ref{msq}),
becomes for closed strings
\begin{equation}
\label{msqc}
  L_0
  =
  - \tfrac{1}{8} \ls^2 m^2
  +
  \tfrac{1}{2} k_\mu k^\mu
  +
  N
  -
  1
  \ .
\end{equation}
Virasoro operators $\Lc_m$ for left-movers
are defined analogously to those for right-movers,
equations~(\ref{hmm}) and~(\ref{Lm}),
\begin{equation}
\label{hpp}
  h_{++}
  =
  2
  \sum_{m=-\infty}^\infty
  \Lc_m
  \zc^m
\end{equation}
with
\begin{equation}
\label{Lmp}
  \Lc_m
  \equiv
  \tfrac{1}{2}
  \eta_{\mu\nu}
  \sum_{n=-\infty}^\infty
  \alphac_{m-n}^\mu \alphac_n^\nu
  \ .
\end{equation}
The left-moving Virasoro operator $\Lc_0$ satisfies an equation
analogous to that~(\ref{msqc}) of the right-moving operator,
\begin{equation}
\label{msqp}
  \Lc_0
  =
  - \tfrac{1}{8} \ls^2 m^2
  +
  \tfrac{1}{2} \kc_\mu \kc^\mu
  +
  \Nc
  -
  1
  \ ,
\end{equation}
where $\Nc$ is the left-moving number operator analogous
to the right-moving operator~(\ref{L0N}),
\begin{equation}
\label{L0Np}
  \delta_{\mu\nu}
  \sum_{n=1}^\infty
  \alphac_{-n}^\mu \alphac_n^\nu
  \equiv
  \Nc
  \ .
\end{equation}
The operator $m^2$ gives the mass squared of the state,
which must be the same for both right- and left-movers.

Acting on physical in-states, both $L_0$ and $\Lc_0$ must vanish,
which implies that the mass squared $m^2$ of a state is given by
\begin{equation}
\label{mgraviton}
  \tfrac{1}{4} \ls^2 m^2
  =
  \tfrac{1}{2} k_\mu k^\mu
  +
  N
  +
  \tfrac{1}{2} \kc_\mu \kc^\mu
  +
  \Nc
  -
  2
  \ ,
\end{equation}
and that the number operators are related by
\begin{equation}
\label{Ngraviton}
  \tfrac{1}{2} k_\mu k^\mu
  +
  N
  =
  \tfrac{1}{2} \kc_\mu \kc^\mu
  +
  \Nc
  \ ,
\end{equation}
which is called the level-matching condition.

\subsection{Closed-string tachyon}

The vacuum state of the closed string,
the state in which all quantum numbers are zero, has negative mass squared
\begin{equation}
\label{tachyonc}
  \tfrac{1}{2} \ls^2 m^2
  =
  -4
  \ ,
\end{equation}
so is tachyonic, just like the vacuum state of the open string,
equation~(\ref{tachyono}),
but with twice the imaginary mass.

The closed-string tachyon is a tensor product of right- and left-moving
open-string tachyons
\cite[\S10.5]{Polchinski:1998b}.

\subsection{Graviton, dilaton, and 2-form}
\label{graviton-sec}

The closed string sector includes massless states.
According to conditions~(\ref{mgraviton}) and~(\ref{Ngraviton}),
such massless states have
one of $N$ or $\frac{1}{2} k_\mu k^\mu$ equal to 1
and the other equal to 0,
along with
one of $\Nc$ or $\frac{1}{2} \kc_\mu \kc^\mu$ equal to 1
and the other equal to 0.
Thus massless closed-string eigenstates
are tensor products of right- and left-moving massless gauge bosons,
which have respectively right- and left-handed $\Cl(11,1)$ chirality.

%In what follows it is convenient to denote the $t$-bit flip of
%a spinor index $a$ with an overdot $\dot{a}$.

The chirality of a tensor product is the sum of the chiralities,
so the chirality of a closed string is always zero.
However, spin is the eigenvalue
%of $\Cl(10)$ chirality $\var_{yzrgb}$ before grand symmetry breaking, and
of colour chirality $\varkappa_{rgb}$ (after grand symmetry breaking),
not of $\Cl(11,1)$ chirality $\varkappa_{tyzrgb}$.
Conjugation flips all bits except the $t$-bit,
which flips a particle to its anti-particle partner of opposite spin.
But flipping just the $t$-bit
flips a particle to its anti-particle partner of the same spin.
Therefore
massless, chargeless bosons of spin either 0 or 2 can be obtained by tensoring
a right-handed massless gauge boson
%$\{ \bepsilon_{\bar{b}} , \bepsilon_{a} \} \spinordot$
with its left-handed antiboson partner
of respectively opposite spin
%$\{ \bepsilon_{\dot{b}} , \bepsilon_{\dot{\bar{a}}} \} \spinordot$
(flip all bits but $t$),
or like spin
%$\{ \bepsilon_{\dot{\bar{b}}} , \bepsilon_{\dot{a}} \} \spinordot$
(flip just the $t$-bit).

Having no ends on the fermionic D-brane,
the closed string must be not only chargeless,
but completely neutral under all internal gauge transformations, meaning
invariant under (commuting with)
%all $\SU(16)$ transformations before grand symmetry breaking, or
all $\SU(8)_R \times \SU(8)_L$ transformations after grand symmetry breaking.
For example, a Kaluza-Klein gauge boson
$\{ \bepsilon_a , \bepsilon_{\bar{a}} \} \spinordot$
(see \cite[\S2]{Hamilton:2026a} for notation)
is chargeless, but its charges $a$ and $\bar{a}$ attach to the D-brane,
so it must be an open string.
To be completely gauge neutral,
a massless closed string mode must be a trace over tensor products
of all right-handed massless gauge bosons with their left-handed antiboson
partners,
including the 5 right-handed Kaluza-Klein gauge bosons of the D-brane,
the 7 right-handed Kaluza-Klein gauge bosons of the 14-torus,
and the 56 right-handed gauge bosons of the bosonic 14-torus:
\begin{equation}
\label{closedstring}
  \sum_\mu
  \lvert 1^\mu \rangle \otimes \lvert \onec^\mu \rangle
  +
  \sum_{k_\mu k^\mu = 2}
  \lvert k^\mu \rangle \otimes \lvert \kc^\mu \rangle
  \ .
\end{equation}
The first sum is over the $5 + 7 = 12$
right-handed Kaluza-Klein modes of the D-brane and 14-torus,
while the second sum is over the $n(n{+}1) = 56$
right-handed minimal momentum modes of the $\SU(8)_R$ torus,
those with momentum squared $k_\mu k^\mu = 2$.

The spins of the right-handed massless boson
$\vert 1^\mu \rangle$ or $\vert k^\mu \rangle$
and its left-handed antiboson partner
$\vert \onec^\mu \rangle$ or $\vert \kc^\mu \rangle$
may each be either $+1$ or $-1$.

If the spins point in the same direction, $++$ or $--$,
the closed string is a spin~2 graviton,
with two spin states $\pm 2$.
The two spin states are conjugates of each other.

If the spins point in opposite directions, $+-$ or $-+$,
the two states can combine either as a symmetric trace
$({+}{-} \ {+}\  {-}{+})/\sqrt{2}$
yielding the spin~0 dilaton,
or else as an antisymmetric 2-form
$({+}{-} \ {-}\  {-}{+})/\sqrt{2}$,
the spin~0 pseudoscalar Kalb-Ramond field \cite{Kalb:1974}.

%Equation~(\ref{closedstring}) describes closed strings
%after grand symmetry breaking.
%What about before grand symmetry breaking?
%Before grand symmetry breaking spacetime has
%$12{+}15 = 27$ dimensions,
%which, as in M-theory, is one more than the canonical number.
%The theory before grand symmetry breaking is not a string theory,
%and it is not clear what the spectrum of modes would be.
%%If the graviton could somehow be described as a closed string,
%%then it would be a direct product of open-string modes of opposite
%%$\Cl(11,1)$ chirality, therefore have zero $\Cl(11,1)$ chirality,
%%therefore zero spin.

\section{The dilaton and peudoscalar as candidates for dark matter}
\label{dilaton-sec}

In string theory, the dilaton $\Phi$ admits a coupling to the curvature
through the renormalizable action
%\cite[eq.~(3.4.53)]{Green:1987a},
%\cite[eq.~(3.7.6)]{Polchinski:1998a},
\cite[eq.~(3.96)]{Becker:2007}
\begin{equation}
\label{dilatonaction}
  S_\Phi
  =
  \int_{\textrm{i}}^{\textrm{f}}
  \Lag \, \ddi{2} \sigma^{01}
  \ , \quad
  \Lag
  =
  \frac{1}{4\pi} \,
  \sqrt{-h} \, \Phi \, R^{(2)}
  \ ,
\end{equation}
where $R^{(2)}$ is the Ricci scalar on the worldsheet of the dilaton.
Suppose that the dilaton $\Phi$ acquires a constant nonzero expectation value
$\langle \Phi \rangle$.
The action~(\ref{dilatonaction})
would then be a total derivative, equal to $\langle \Phi \rangle$
times the Euler characteristic $\chi$ of the 2 dimensional worldsheet,
a topological quantity.
Scattering amplitudes of closed strings can be evaluated in terms
of a path integral,
in which the integral over all closed worldsheets
becomes a sum over topologies of the worldsheet.
The exponential of the action in the path integral contributes,
for each value of the Euler characteristic, a factor
$\ee^{-S_\Phi} = \ee^{-\langle \Phi \rangle \chi} = g_s^{-\chi}$,
where $g_s$ is the closed-string coupling parameter,
which measures the strength of the gravitational coupling.
In this fashion one concludes that the gravitational coupling parameter
$g_s$ equals the exponential of the dilaton expectation value
\cite[eq.~(3.114)]{Becker:2007},
\begin{equation}
\label{gs}
  g_s
  =
  \ee^{\langle \Phi \rangle}
  \ .
\end{equation}

The action~(\ref{dilatonaction}) implies that the dilaton interacts
with gravitational strength.
If the dilaton were massless,
it would produce a long range attractive spin~0 force similar to
spin~2 gravity, but no such force is observed \cite{Will:2005va}.
Therefore the dilaton must be massive.
Since the dilaton interacts with only gravitational strength,
which is to say extremely weakly,
a dilaton particle would be effectively stable,
so it could potentially be the cosmological dark matter
\cite{Cho:1998}.
The dilaton is potentially ultralight \cite{Arvanitaki:2015,Hubisz:2024}.

%In standard supersymmetric string theory,
%the dilaton is one of a potentially large number of scalar fields
%called moduli fields.
%Such moduli fields can cause problems in cosmology
%(the cosmological moduli problem),
%overclosing the Universe if too many are generated at reheating
%at the end of inflation
%\cite{Ibanez:2012}.
%%\cite{Peloso:2003}.
%%\cite{Dine:2022}.
%The present theory differs in that there is just one dilaton field,
%not a plethora of moduli fields.

The antisymmetric pseudoscalar violates parity (P) and CP,
and the particles it potentially gives rise to
are widely considered a candidate for dark matter in the form of
a bosonic condensate of ultralight axions,
e.g.~\cite{Chadhaday:2021,Adams:2023}.
Unlike the dilaton, the axion cannot acquire mass by spontaneous symmetry
breaking, but it may acquire a small mass through non-perturbative effects
\cite{Marsh:2016}.
The possibility that the pseudoscalar might generate dynamical torsion
is reviewed by \cite{Hammond:2002rm}, which provides historical context
and many references.

\section{Fermions on the D-brane}
\label{Dbrane-sec}

D-branes are by definition boundaries
that carry the endpoints of open strings
\cite[\S8.7]{Polchinski:1998a}, \cite{Sen:1999a}.
In $\Cl(11,1)$ string theory,
the endpoints of open strings attach to fermions that live in the
11+1 dimensions of $\Cl(11,1)$.
Let the action of fermions on the D-brane be the usual Dirac action
\begin{equation}
\label{diracaction}
  S_f
  =
  \int
  \bar{\psi} \cdot ( \bDD + \bM ) \psi
  \  e \, \ddi{12} X^{0 ... 11}
  \ ,
\end{equation}
where $\bM$ is a mass matrix,
and $\bDD$ is the Dirac operator
\begin{equation}
\label{diracD}
  \bDD
  \equiv
  \bgamma^{k^\pm} \! e_{k^\pm}{}^\mu \DD_\mu
  \ ,
\end{equation}
with $e_{k^\pm}{}^\mu$ a 12~dimensional (inverse) vielbein,
and $\DD_\mu$ a covariant derivative.
The vielbein constitutes the coefficients of a vector
1-form $\be \equiv e^{k^\pm}{}\!\!_\mu \bgamma^\pm_k \dd X^\mu$
that relates a local orthonormal frame $\bgamma^\pm_k$
to coordinate 1-forms $\dd X^\mu$
on the 11+1 dimensional manifold.
The factor $e \equiv \det (  e^{k^\pm}{}\!\!_\mu )$
in the 12-volume element is the determinant of the vielbein,
which serves to ensure that the 12-volume element
$e \, \ddi{12} X^{0 ... 11}$ transforms like a scalar
rather than a pseudoscalar.
Extremization of the fermion action~(\ref{diracaction})
implies the Dirac equation
\begin{equation}
\label{diraceq}
  ( \bDD + \bM ) \psi
  =
  0
  \ .
\end{equation}

The covariant derivative $\DD_\mu$
involves a 12 dimensional Lorentz connection $\bGamma_\mu$
and a gauge connection $\bA_\mu$,
\begin{equation}
  \DD_\mu \psi
  =
  \left( \partial_\mu
  +
  \tfrac{1}{2} \bGamma_\mu
  +
  g \bA_\mu
  \right) \psi
  \ .
\end{equation}
In the absence of an external gauge field,
free fermion eigenstates are solutions of the Dirac equation~(\ref{diraceq})
with $\bA_\mu = 0$.
However, the D-brane is curved,
becoming a Calabi-Yau manifold after symmetry breaking to the standard model
\cite[\S7]{Hamilton:2026a},
and the Lorentz connection $\bGamma_\mu$ is nonzero.

A free fermion eigenstate has a definite energy-momentum,
equation~(\ref{eipx11}),
which fixes preferred time and longitudinal directions
$\bgamma_0 = \im \bgamma^-_t$ and
$\bgamma_3 = \bgamma^+_t \bgamma^+_y \bgamma^-_y \bgamma^+_z \bgamma^-_z$,
equations~(\ref{vectorsspin10ew0}) and~(\ref{vectorsspin10ew3}).
%In coordinates aligned with the preferred frame,
%the solution of the Dirac equation~(\ref{diraceq}) extends as an exponential
%$\sim \ee^{\im ( p_0 X^0 + p_{11} X^{11} )}$,
%at least locally,
%in the time and longitudinal directions $X^0$ and $X^{11}$.
The D-brane lies in the plane transverse to the time and longitudinal
directions.
At each point on the D-brane there is a locally flat frame
aligned with the weak and colour vectors $\bgamma^\pm_k$, $k = y,z,r,g,b$,
but the curvature implies that the locally flat frame is not preserved
under parallel transport around the D-brane.
The condition that the D-brane form a Riemannian manifold
implies that the locally flat frame is rotated by some element
of (a subgroup of) $\Spin(10)$ under parallel transport.
Thus the vielbein $e^{k^\pm}{}\!\!_\mu$
can be taken to be the unit $2 \times 2$ matrix in the time and longitudinal
directions, and an element of $\Spin(10)$ in the transverse directions.
The Lorentz connection $\bGamma_\mu$ is then
a sum over the 45 bivector generators $\bgamma_A$ of $\Spin(10)$,
\begin{equation}
\label{connection10}
  \bGamma_\mu
  =
  \bGamma_\mu^A \bgamma_A
  \ .
\end{equation}

In $\Cl(11,1)$,
the non-vanishing components of the mass matrix $\bM$ comprise those arising
from the grand Higgs field $\langle \bT \rangle$,
equation~(\ref{Higgsnuvac}),
which generates a Majorana mass for the right-handed neutrino by
flipping its $t$-bit,
and from the electroweak Higgs field $\langle \bH \rangle$,
\cite[eq.~(29)]{Hamilton:2022b},
which generates Dirac masses for all fermions by flipping their $y$-bits.
As is well known, mass eigenstates are not generation eigenstates.
The mass mixing matrix between quarks is called the
Cabibbo-Kobayashi-Maskawa (CKM) matrix \cite{Cabibbo:1963,Kobayashi:1973},
and that between leptons is called the
Pontecorvo-Maki-Nakagawa-Sakata (PMNS) matrix \cite{Pontecorvo:1957,Maki:1962}.

The Dirac equation~(\ref{diraceq}) implies that,
in the preferred locally inertial frame
aligned with the time and longitudinal directions,
%$\bgamma_0$ and $\bgamma_3$,
a mass $m$ eigenstate of a fermion $\psi$ satisfies the wave equation
\begin{equation}
\label{p2eq}
  \left( p_0 p^0 + p_{11} p^{11} + \Delta_{10} + m^2 \right) \psi
  =
  0
  \ ,
\end{equation}
where $\Delta_{10} \equiv \sum_{\mu = 1}^{10} \DD_\mu \DD^\mu$
is the spatial Laplacian on the compact D-brane.
The lowest energy modes on the D-brane are those for which the
Laplacian vanishes,
\begin{equation}
\label{laplacianeq}
  \Delta_{10} \psi
  =
  0
  \ .
\end{equation}
Such modes are called zero modes.
A Laplacian with non-vanishing eigenvalue yields higher energy modes,
but if the D-brane is tiny,
those modes will have a correspondingly high mass.

\section{Conclusions}
\label{conclusion-sec}

This paper continues the exploration of Clifford(11,1) string theory
initiated by \cite{Hamilton:2026a}.
The theory is essentially
classic 1970s-style nonsupersymmetric, bosonic string theory,
but reimagined as a theory of all the forces, not just the strong force.
Whereas in the classic theory strings connecting quark-antiquark pairs
were mesons (pions),
in the proposed theory those strings are gluons.
It has been understood since 1995 \cite{Polchinski:1995mt}
that the endpoints of open strings reside on surfaces called D-branes,
so in modern parlance, the quark-antiquark pairs would reside on a D-brane
boundary of open strings.
As pointed out by \cite{Hamilton:2026},
the textbook argument
that bosonic string theory does not admit fermions
rejected not that classic theory,
but rather
%in a classic piece of misdirection,
a theory in which fermions are themselves strings
(e.g.\ \cite[Ch.~4, p.~109]{Becker:2007}:
``The second unsatisfactory feature of the bosonic string theory is that
the spectrum (of both open and closed strings) does not contain fermions'').
The advantage of the classic theory is that it correctly reproduces
the algebraic relations between fermions and bosons seen in the standard model,
whereas supersymmetry does not.

The basic inputs considered in Paper~I \cite{Hamilton:2026a}
were, first, that a generation of fermions of the standard model,
including their internal and Weyl degrees of freedom,
fit inside the spinor representation of $\Spin(11,1)$
\cite{Hamilton:2022b},
and second, that the gauge group should satisfy the Chan-Paton condition
that it transform in a tensor representation of the spinor representation.
The Brauer-Weyl (1935) theorem \cite{Brauer:1935}
states that the algebra of tensor products of
the spinor representation of $\Spin(K,M)$
is isomorphic to the Clifford algebra $\Cl(K,M)$.
From these basic inputs \cite{Hamilton:2026a} argued
that the fermions of the standard model
fill out a curved D-brane of 11+1 spacetime dimensions,
and that bosons fill out the additional 14 dimensions of a maximal
compactification torus of the rank~14 subgroup
$\SU(8)_R \times \SU(8)_L$ of the group $G^2(10) = \U(16)$
generated by multivectors of grade 2~(mod~4) in $\Cl(10)$.

The present paper has checked the consistency of the proposed
$\Cl(11,1)$ bosonic string theory in various respects.
Section~\ref{anomalySUn-sec}
shows that the proposed theory has no gauge or gravitational anomalies.
In nonsupersymmetric theories in $4n$ dimensions, the only potential anomalies
arise from gauge or mixed gauge-gravity anomalies
from spin $\tfrac{1}{2}$ fermions.
The reason for the absence of gauge anomalies in $\Cl(11,1)$ is
straightforward:
right- and left-handed fermions transform in matching conjugate
representations of the gauge group
(whether that group be $\SU(16)$, $\SU(8)_R \times \SU(8)_L$,
or Pati-Salam),
such that
the fermions could (in principle) be combined into massive Dirac fermions,
and this is a sufficient condition for the total gauge anomaly to vanish
\cite{Alvarez-Gaume:1983b,Bilal:2008,Alvarez-Gaume:2022}.
The only potential mixed gauge-gravitational anomaly arises
from fermion loops attached to an odd number of gauge bosons and an even
number of gravitons,
but that anomaly proves to vanish for (subgroups of) gauge groups satisying
the Chan-Paton condition.

%This simplicity is to be contrasted with the
%subtlety with which anomalies vanish in 10 dimensional superstring theory
%\cite{Green:1984,Green:1985}.
%The vanishing of anomalies in the standard model is of course
%precisely because right- and left-handed fermions are able to combine
%into massive Dirac fermions;
%which in fact happens through the mediation of the electroweak Higgs field.
%%Why invoke a complicated solution when the standard model suggests
%%a simple one?

Section~\ref{modes-sec} derives the eigenmodes of the bosonic string theory.
This is mostly standard textbook material,
except that the fermionic D-brane boundary of the open strings
is permitted to be curved.
A key result is that the string equations of motion~(\ref{eqmotz})
in a curved space
admit open-string solutions that are purely holomorphic (right-moving)
or purely antiholomorphic (left-moving),
without an associated closed-string solution
(which would be a linear combination of holomorphic and antiholomorphic modes).
Holomorphic and antiholomorphic modes correspond respectively to
modes of $\SU(8)_R$ and $\SU(8)_L$,
which transform respectively right- and left-handed fermions and gauge bosons
(and their left- and right-handed antifermion and antiboson partners).
The division into holomorphic and antiholomorphic modes becomes
possible only after grand symmetry breaking from $\SU(16)$
to $\SU(8)_R \times \SU(8)_L$.
This is consistent with the conclusion that the theory becomes
a string theory only after grand symmetry breaking,
when the number of dimensions drops from 27 to 26.

Section~\ref{closed-sec} finds the closed-string eigenmodes of the theory.
Having no endpoints that terminate on the fermionic D-brane,
closed strings must be not only charge-free,
but completely neutral under all gauge transformations.
Closed strings are obtained as tensor products of open strings,
and the neutral condition means that a closed string must be a
trace~(\ref{closedstring}) over tensor products of all right-handed
gauge bosons with their left-handed antiboson partners, including
the gauge bosons of the fermionic D-brane and of the bosonic 14-torus.
The only massless closed-string modes are then
the spin~2 graviton, the spin~0 dilaton, and the spin~0 pseudoscalar
Kalb-Ramond field \cite{Kalb:1974}.
There is also the closed-string tachyon,
which is a tensor product of right- and left-moving open-string tachyons.
The limited number of closed-string states contrasts with superstring theory,
where the graviton is part of multiplet of massless fields
(including one or more spin~$\tfrac{3}{2}$ gravitinos)
with interactions of gravitational strength.

Section~\ref{dilaton-sec} considers the possibility that the spin~0 dilaton
or the spin~0 pseudoscalar could be the dark matter.
The spin~0 dilaton must be massive,
since there is no evidence for a force of gravitational strength
mediated by a spin~0 particle.
Since the dilaton interacts only extremely weakly, with gravitational strength,
the massive dilaton would be stable.
The spin~0 pseudoscalar
is a source of P and CP violation,
and is widely considered a possible origin for a promising dark matter
candidate, a bosonic condensate of ultralight axions \cite{Chadhaday:2021}.
%Again, the situation contrasts with superstring theory,
%where the dilaton is one of a potentially large number of scalar fields
%called moduli fields,
%which can cause problems in cosmology if too many are generated
%at reheating at the end of inflation
%\cite{Ibanez:2012}.

Section~\ref{Dbrane-sec} discusses the eigenmodes of fermions on
the fermionic D-brane.
The lowest energy fermionic eigenmodes,
satisfying equation~(\ref{laplacianeq}),
are called the zero modes of the Dirac equation.

%The number of fermion generations, \S\ref{generation-sec}, is,
%according to the Atiyah-Singer index theorem \cite{He:2020},
%half the absolute value of the Euler characteristic $\chi$
%of the compact manifold.
%As argued by \cite{Hamilton:2026a},
%the holonomy group of the fermionic manifold
%must be a subgroup of the gauge group,
%so must become a product of a weak Calabi-Yau 2-fold
%and a colour Calabi-Yau 3-fold after symmetry breaking to the
%standard model $\U(1)_Y \times \SU(2)_L \times \SU(3)_c$,
%and then simply a colour Calabi-Yau 3-fold after symmetry breaking to the
%present-day gauge group
%$\U(1)_Q \times \SU(3)_c$.
%Several Calabi-Yau three-folds are known with
%$\tfrac{1}{2} |\chi| = 3$, hence 3 generations
%\cite{Kreuzer:2002,Kreuzer:2010,Candelas:2018}.

Any theory lives or dies in the crucible of observation and experiment.
By construction,
the $\Cl(11,1)$ bosonic string theory considered in the present paper
and its companion \cite{Hamilton:2026a}
is consistent with,
indeed to a considerable extent motivated by, all extant data.
Because the model is so specific, one might hope that it will be
ruled out, or not, by observation or experiment in the not too distant future.
%If definitive evidence for supersymmetry is found,
%then $\Cl(11,1)$ string theory is ruled out.
%Meanwhile, we hope that some readers,
%disheartened perhaps by the failure to discover evidence for supersymmetry
%at the LHC,
%may be persuaded to contemplate that discarding supersymmetry altogether,
%not just allowing it to be broken, may be a way to make progress.

\bmhead{Acknowledgements}

The authors thank several anonymous reviewers for many constructive
comments and helpful suggestions that materially improved the paper,
and led to the discovery of some errors and inadequacies.

\section*{Funding}

This research did not receive any specific grant from funding agencies
in the public, commercial, or not-for-profit sectors.

\section*{Data}

This research has no associated data.

%\onecolumngrid

\begin{appendices}

\section{Lorentz generators}
\label{lorentz-sec}

After grand symmetry breaking,
the relation between Lorentz generators $\bgamma_i \wedgie \bgamma_j$
of the Dirac algebra
and $\Spin(11,1)$ multivectors
is \cite[eqs.~(24)]{Hamilton:2022b}
\begin{subequations}
\label{lorentzspin10ew}
\begin{align}
\label{lorentzspin10ewJs1}
  J \sigma_1
  &=
  - \bgamma^+_t \bgamma^+_y \bgamma^+_z \bgamma^-_r \bgamma^-_g \bgamma^-_b
  \ ,
\\
\label{lorentzspin10ewJs2}
  J \sigma_2
  &=
  \bgamma^+_t \bgamma^+_y \bgamma^+_z \bgamma^+_r \bgamma^+_g \bgamma^+_b
  \ ,
\\
\label{lorentzspin10ewJs3}
  I_{rgb}
  =
  J \sigma_3
  &=
  \bgamma^+_r \bgamma^-_r \bgamma^+_g \bgamma^-_g \bgamma^+_b \bgamma^-_b
  \ ,
\\
\label{lorentzspin10ews1}
  \sigma_1
  &=
  \im \bgamma^-_t \bgamma^-_y \bgamma^-_z \bgamma^+_r \bgamma^+_g \bgamma^+_b
  \ ,
\\
\label{lorentzspin10ews2}
  \sigma_2
  &=
  \im \bgamma^-_t \bgamma^-_y \bgamma^-_z \bgamma^-_r \bgamma^-_g \bgamma^-_b
  \ ,
\\
\label{lorentzspin10ews3}
  I_{tyz}
  =
  \sigma_3
  &=
  -\im \bgamma^+_t \bgamma^-_t \bgamma^+_y \bgamma^-_y \bgamma^+_z \bgamma^-_z
  \ .
\end{align}
\end{subequations}
The commutation rules of the basis elements~(\ref{lorentzspin10ew})
of the Lie algebra are those of the Lorentz algebra.
The 6 Lorentz generators~(\ref{lorentzspin10ew}) all have grade 6.
%They are not bivectors,
%but they nevertheless generate Lorentz transformations.
The 8 basis elements of the complete Lie algebra of Lorentz transformations
comprise the 6 Lorentz generators~(\ref{lorentzspin10ew})
along with the unit element and the pseudoscalar $J$,
equation~(\ref{Jrotboost}).

The 3+1 Dirac vectors $\bgamma_i$, $i = 0,1,2,3$,
that yield the Lorentz generators~(\ref{lorentzspin10ew})
can be deduced from $\sigma_i = \bgamma_0 \bgamma_i$, $i = 1,2,3$,
and are \cite[eqs.~(25)]{Hamilton:2022b}
\begin{subequations}
\label{vectorsspin10ew}
\begin{align}
\label{vectorsspin10ew0}
  \bgamma_0
  &=
  \im \bgamma^-_t
  \ ,
\\
\label{vectorsspin10ew1}
  \bgamma_1
  &=
  \bgamma^-_y \bgamma^-_z \bgamma^+_r \bgamma^+_g \bgamma^+_b
  \ ,
\\
\label{vectorsspin10ew2}
  \bgamma_2
  &=
  \bgamma^-_y \bgamma^-_z \bgamma^-_r \bgamma^-_g \bgamma^-_b
  \ ,
\\
\label{vectorsspin10ew3}
  \bgamma_3
  &=
  \bgamma^+_t \bgamma^+_y \bgamma^-_y \bgamma^+_z \bgamma^-_z
  \ .
\end{align}
\end{subequations}
The Dirac vectors~(\ref{vectorsspin10ew}) satisfy the Dirac algebra:
the vectors anticommute with each other,
and their scalar products form the Minkowski metric.

The 12~dimensional pseudoscalar $J$ is
\begin{equation}
\label{Jrotboost}
  J
  \equiv
  I_{tyzrgb}
  =
  \underset{\textrm{boost}}{\bgamma_0 \bgamma_3} ~ \underset{\textrm{rotation}}{\bgamma_1 \bgamma_2}
  =
  \underset{\textrm{boost}}{I_{tyz}} ~ \underset{\textrm{rotation}}{I_{rgb}}
  %=
  %-\im \bgamma^+_t \bgamma^-_t \bgamma^+_y \bgamma^-_y \bgamma^+_z \bgamma^-_z
  %\bgamma^+_r \bgamma^-_r \bgamma^+_g \bgamma^-_g \bgamma^+_b \bgamma^-_b
  \ .
\end{equation}

\section{Super-Hamiltonian treatment of the brane action}
\label{braneaction-sec}

This Appendix derives the Hamiltonian equations of motion~(\ref{hamstring})
of a $p$-brane from a super-Hamiltonian treatment of the generalization
of the string action~(\ref{nambugotoaction}) to arbitrary dimensions.
The term super-Hamiltonian \cite[p.~488]{MTW:1973}
refers to a covariant treatment of a Hamiltonian as a scalar,
in place of the usual noncovariant treatment
of the Hamiltonian as the time component of a spacetime vector.

The Nambu-Goto \cite{Goto:1971} action of a $p$-brane
($p = 0$ for particles, $p = 1$ for strings)
evolving from initial time $\tau_\textrm{i}$ to final time $\tau_\textrm{f}$ is
\begin{equation}
\label{nambugotopaction}
  S
  =
  \int_{\textrm{i}}^{\textrm{f}}
  \Lag \, \ddi{p+1} \sigma^{0 ... p}
  \ , \quad
%\end{equation}
%with Lagrangian $\Lag(X^\mu, U_\alpha{\vphantom{U}}^\mu)$
%a function of coordinates $X^\mu$ and velocities
%$U_\alpha{\vphantom{U}}^\mu \equiv \partial X^\mu / \partial \sigma^\alpha$
%along the worldsheet of the brane,
%\begin{equation}
%\label{nambugotoplagrangian}
  \Lag %(X^\mu, U_\alpha{\vphantom{U}}^\mu)
  =
  - T \sqrt{-h}
  =
  - T
  \sqrt{-\bigl\lvert
  g_{\mu\nu} U_\alpha{\vphantom{U}}^\mu U_\beta{\vphantom{U}}^\nu
  \bigr\rvert}
  \ ,
\end{equation}
where $T$ is the tension, the mass per unit length$^p$ of the brane,
$\ddi{p+1} \sigma^{0 ... p}$
is the pseudoscalar $(p{+}1)$-volume form of the brane,
and $h$ is the determinant of the metric on the $(p{+}1)$-dimensional
worldsheet of the brane.
The Lagrangian $\Lag$ is to be regarded as a function
$\Lag(X^\mu, U_\alpha{\vphantom{U}}^\mu)$
of coordinates $X^\mu$ and velocities
$U_\alpha{\vphantom{U}}^\mu \equiv \partial X^\mu / \partial \sigma^\alpha$.
%The variation of the Lagrangian is
%\begin{equation}
%\label{nambugotopdlagrangian}
%  \delta \Lag
%  =
%  - T \, \delta \sqrt{-h}
%  =
%  - \frac{T \sqrt{-h}}{2} \, \delta\ln h
%  =
%  - \frac{T \sqrt{-h}}{2} h^{\alpha\beta} \, \delta h_{\alpha\beta}
%  =
%  - \frac{T \sqrt{-h}}{2} h^{\alpha\beta} \,
%  \delta ( g_{\mu\nu} U_\alpha{\vphantom{U}}^\mu U_\beta{\vphantom{U}}^\nu )
%  \ .
%\end{equation}
The momenta conjugate to the coordinates $X^\mu$ are
\begin{equation}
\label{momentap}
  P^\alpha{}_\mu
  \equiv
  \frac{\partial \Lag}{\partial U_\alpha{\vphantom{U}}^\mu}
  =
  - T \sqrt{-h} h^{\alpha\beta} g_{\mu\nu} U_\beta{\vphantom{U}}^\nu
  \ ,
\end{equation}
%The variation of the action~(\ref{nambugotopaction}) is
%\begin{equation}
%  \delta S
%  =
%  \oint
%  P^\alpha{}_\kappa \delta X^\kappa
%  \, \ddi{p} \sigma^{0 ... \not{\alpha} ... p}
%  -
%  \int_{\textrm{i}}^{\textrm{f}}
%  \left(
%  \frac{\partial P^\alpha{}_\kappa}{\partial \sigma^\alpha}
%  -
%  \frac{\partial \Lag}{\partial x^\kappa}
%  \right)
%  \delta X^\kappa
%  \, \ddi{p+1} \sigma^{0 ... p}
%  \ .
%\end{equation}
and the Euler-Lagrange equations of motion are
\begin{equation}
\label{dmomentap}
  \frac{\partial P^\alpha{}_\kappa}{\partial \sigma^\alpha}
  =
  \frac{\partial \Lag}{\partial X^\kappa}
  =
  -
  \frac{T \sqrt{-h}}{2} h^{\alpha\beta}
  \frac{\partial g_{\mu\nu}}{\partial X^\kappa}
  U_\alpha{\vphantom{U}}^\mu U_\beta{\vphantom{U}}^\nu
  =
  \frac{1}{2T \sqrt{-h}} h_{\alpha\beta}
  \frac{\partial g^{\mu\nu}}{\partial X^\kappa}
  P^\alpha{}_\mu P^\beta{}_\nu
%  =
%  -
%  T \sqrt{-h} h^{\alpha\beta}
%  \Gamma_{\mu\nu\kappa}
%  U_\alpha{\vphantom{U}}^\mu U_\beta{\vphantom{U}}^\nu
%  =
%  \frac{1}{T \sqrt{-h}} h_{\alpha\beta}
%  \Gamma^{\mu\nu}{}_\kappa
%  P^\alpha{}_\mu P^\beta{}_\nu
  \ .
\end{equation}
The derivatives of the metric are coordinate connections,
also known as Christoffel symbols,
$\partial g_{\mu\nu} / \partial X^\kappa = 2 \Gamma_{(\mu\nu)\kappa}$
and
$\partial g^{\mu\nu} / \partial X^\kappa = - 2 \Gamma^{(\mu\nu)}{}_\kappa$.

In super-Hamiltonian form, the brane action~(\ref{nambugotopaction}) is
\begin{equation}
\label{nambugotohamaction}
  S =
  \int_{\textrm{i}}^{\textrm{f}}
  \left(
  P^\alpha{}_\mu \frac{\partial X^\mu}{\partial \sigma^\alpha}
  -
  H
  \right)
  \ddi{p+1} \sigma^{0...p}
  \ ,
\end{equation}
with super-Hamiltonian
$H ( X^\mu , P^\alpha{}_\mu , h_{\alpha\beta} )$
a function not only of coordinates
$X^\mu$ and momenta $P^\alpha{}_\mu$,
but also of the components $h_{\alpha\beta}$
of an independent worldsheet metric,
\begin{equation}
\label{ham}
  H ( X^\mu , P^\alpha{}_\mu , h_{\alpha\beta} )
  \equiv
  - \, \frac{1}{2T\sqrt{-h}} h_{\alpha\beta} g^{\mu\nu}
  P^\alpha{}_\mu P^\beta{}_\nu
  -
  \frac{(p-1) T \sqrt{-h}}{2}
  \ .
\end{equation}
The choice~(\ref{ham}) of Hamiltonian is dictated by the requirement that it
reproduce the Lagrangian equations of motion~(\ref{dmomentap})
that follow from the action~(\ref{nambugotopaction}).
In the Hamiltonian approach one cannot simply assert a priori
that the worldsheet metric $h_{\alpha\beta}$
satisfies the condition~(\ref{hab}) that it be induced from the
spacetime metric $g_{\mu\nu}$;
rather, that condition~(\ref{hab}) should emerge as an equation of motion.
Variation of the action~(\ref{nambugotohamaction}) gives
\begin{align}
\label{dnambugotohamaction}
  &
  \delta S
  =
  \oint
  \frac{1}{\sqrt{-h}}
  P^\alpha{}_\mu \delta X^\mu \, \ddi{p} \sigma^{0 ... \not{\alpha} ... p}
\\
  \nonumber
  &
  +
  \int_{\textrm{i}}^{\textrm{f}}
  \left(
  \delta P^\alpha{}_\mu
  \left(
  \frac{\partial X^\mu}{\partial \sigma^\alpha}
  -
  \frac{\partial H}{\partial P^\alpha{}_\mu}
  \right)
  -
  \left(
  \frac{\partial P^\alpha{}_\mu}{\partial \sigma^\alpha}
  +
  \frac{\partial H}{\partial X^\mu}
  \right)
  \delta X^\mu
  -
  \frac{\partial H}{\partial h_{\alpha\beta}}
  \delta h_{\alpha\beta}
  \right)
  \ddi{p+1} \sigma^{0...p}
  \ .
\end{align}
Vanishing of the surface term requires either
$P^\alpha{}_\mu = 0$
or $\delta X^\mu = 0$ on the boundary,
which are called Neumann and Dirichlet boundary conditions.
Dirichlet boundary conditions $\delta X^\mu = 0$
are standard on the spacelike caps
at the initial and final times $\tau_\textrm{i}$ and $\tau_\textrm{f}$
($\alpha = 0$).
For branes with spatial boundaries, such as open strings,
boundary conditions must also be chosen on the spatial boundary
($\alpha \neq 0$),
and either Neumann or Dirichlet or a mix of boundary conditions
may be appropriate.
Vanishing of the variation~(\ref{dnambugotohamaction}) of the action
yields Hamilton's equations of motion
\begin{subequations}
\label{hamstring}
\begin{alignat}{3}
\label{hamstring1}
  \frac{\partial X^\mu}{\partial \sigma^\alpha}
  &=&
  \frac{\partial H}{\partial P^\alpha{}_\mu}
  &=
  - \frac{1}{T\sqrt{-h}} h_{\alpha\beta}
  g^{\mu\nu}
  P^\beta{}_\nu
  \ ,
\\
\label{hamstring2}
  \frac{\partial P^\alpha{}_\kappa}{\partial \sigma^\alpha}
  &=&
  \ -
  \frac{\partial H}{\partial X^\kappa}
  &=
  \frac{1}{2T\sqrt{-h}} h_{\alpha\beta}
  \frac{\partial g^{\mu\nu}}{\partial X^\kappa}
  P^\alpha{}_\mu P^\beta{}_\nu
  \ ,
\\
\label{hamstring3}
  0
  &=&
  \frac{\partial H}{\partial h_{\alpha\beta}}
  &=
  - \frac{1}{2T\sqrt{-h}}
  \left(
  g^{\mu\nu}
  P^\alpha{}_\mu P^\beta{}_\nu
  -
  \frac{h^{\alpha\beta}}{2}
  \bigl(
  P^\gamma{}_\mu P_\gamma{}^\mu
  + (p-1) T^2 h
  \bigr)
  \right)
  .
\end{alignat}
\end{subequations}
Notice that the equations of motion~(\ref{hamstring1}) and~(\ref{hamstring2})
for the coordinates $X^\mu$ and momenta $P^\alpha{}_\mu$
depend on the worldsheet metric $h_{\alpha\beta}$ only in the combination
$h_{\alpha\beta}/\sqrt{-h}$,
which in the special case of strings is independent
of the normalization of $h_{\alpha\beta}$.
In other words the equations of motion
are conformally invariant in the special case of strings.
Equation~(\ref{hamstring3})
enforces that
$h^{\alpha\beta}$
is proportional to
$g^{\mu\nu} P^\alpha{}_\mu P^\beta{}_\nu$.
Taking the trace of equation~(\ref{hamstring3})
and bearing in mind that
$h_{\alpha\beta} h^{\alpha\beta} = p{+}1$
(the worldsheet dimension),
implies the normalization condition
\begin{equation}
\label{hnorm}
  0
  =
  \frac{\partial H}{\partial \ln|h|}
  =
  h_{\alpha\beta} \frac{\partial H}{\partial h_{\alpha\beta}}
  =
  \frac{p-1}{4 T \sqrt{-h}} 
  \left( 
  P^\gamma{}_\mu P_\gamma{}^\mu + (p+1) T^2 h
  \right)
  \ .
\end{equation}
For all branes except strings, equation~(\ref{hnorm}) implies the normalization
\begin{equation}
\label{Pnorm}
  - T^2 h
  h^{\alpha\beta}
  =
  g^{\mu\nu}
  P^\alpha{}_\mu P^\beta{}_\nu
  \quad
  \mbox{for~} p \neq 1
  \ ,
\end{equation}
which along with the relation~(\ref{hamstring1})
between $U_\alpha{\vphantom{U}}^\mu$ and $P^\alpha{}_\mu$ implies the desired
condition~(\ref{hab}) that the worldsheet metric $h_{\alpha\beta}$
is indeed induced by the spacetime metric $g_{\mu\nu}$.
For strings, the trace~(\ref{hnorm}) vanishes automatically
without placing any normalization constraint on the trace $h$,
\begin{equation}
\label{hnormstring}
  \frac{\partial H}{\partial \ln|h|}
  %=
  %h_{\alpha\beta} \frac{\partial H}{\partial h_{\alpha\beta}}
  =
  0
  \quad
  \mbox{for~} p = 1
  \ .
\end{equation}
Equation~(\ref{hnormstring}) confirms that, for the special case of strings,
the Hamiltonian is invariant under conformal transformations.
This conformal symmetry underlies much of the magic of string theory.

%Hamilton's equations of motion~(\ref{hamstring}) can be written compactly
%as the wave equation
%\begin{equation}
%\label{waveeqbrane}
%  \DD_{\alpha} U^{\alpha}{}_{\kappa}
%  \equiv
%  \partial_{\alpha} U^{\alpha}{}_{\kappa}
%  +
%  \Gamma^{\alpha}_{\beta\alpha} U^{\beta}{}_{\kappa}
%  -
%  \Gamma_{\mu\nu\kappa}
%  U^{\alpha}{}^{\mu}
%  U_{\alpha}{}^{\nu}
%  =
%  0
%  \ ,
%\end{equation}
%where $\DD_\alpha$ is the (torsion-free) covariant derivative,
%and
%$U^\alpha{}_\kappa \equiv h^{\alpha\beta} g_{\kappa\mu} \partial_\beta X^\mu$
%are velocities.
%The connection term
%$\Gamma^\alpha_{\beta\alpha} = \tfrac{1}{2} \partial \ln (-h) / \partial \lambda^\beta$
%(all worldsheet indices),
%enforces covariance with respect to the worldsheet coordinate index
%$\alpha$ of the velocity $U^{\alpha}{}_{\kappa}$,
%while the connection term (Christoffel symbol)
%$\Gamma_{\mu\nu\kappa}$
%(all external indices)
%enforces covariance with respect to the external coordinate index
%$\kappa$ of the velocity $U^{\alpha}{}_{\kappa}$.

For non-strings, $p \neq 1$,
after the normalization~(\ref{Pnorm}) is imposed,
the value of the brane Hamiltonian~(\ref{ham}) is
\begin{equation}
\label{hamnorm}
  H_p = -T \sqrt{-h}
  \quad
  \mbox{for~}
  p \neq 1
  \ .
\end{equation}
For strings, $p = 1$,
let the true induced worldsheet metric be denoted with a happy sign,
$\breve{h}_{\alpha\beta}$,
\begin{equation}
\label{hbrane}
  \breve{h}_{\alpha\beta}
  \equiv
  %g_{\mu\nu}
  %{\partial x^{\mu} \over \partial \lambda^{\alpha}}
  %{\partial x^{\nu} \over \partial \lambda^{\beta}}
  %=
  g_{\mu\nu}
  U_{\alpha}{}^{\mu}
  U_{\beta}{}^{\nu}
  \ .
\end{equation}
For strings, equation~(\ref{hamstring3}) implies that
$h_{\alpha\beta}$
is proportional to the true worldsheet metric
$\breve{h}_{\alpha\beta}$,
but leaves the normalization arbitrary.
For strings, the Hamiltonian~(\ref{ham}),
with momenta
$P^{\alpha}{}_{\mu}$
eliminated in favour of velocities
$U_{\alpha}{}^{\mu}$
using equation~(\ref{hamstring1}),
is
\begin{equation}
\label{ham1norm}
  H_p
  =
  - \tfrac{1}{2} T
  \sqrt{-h} h^{\alpha\beta} \breve{h}_{\alpha\beta}
  \quad
  \mbox{for~}
  p = 1
  \ .
\end{equation}
But for strings, the product
$\sqrt{-h} h^{\alpha\beta}$
is unchanged by the normalization of $h_{\alpha\beta}$,
so can be replaced by
$\sqrt{-\breve{h}} \breve{h}^{\alpha\beta}$.
Thus the string Hamiltonian~(\ref{ham1norm}) is,
regardless of the normalization of $h_{\alpha\beta}$,
\begin{equation}
\label{ham1normp}
  H_p
  =
  - T \textstyle{\sqrt{-\breve{h}}}
  \quad
  \mbox{for~}
  p = 1
  \ ,
\end{equation}
which agrees with the non-string Hamiltonian~(\ref{hamnorm})
if $\sqrt{-h}$ is interpreted as the true determinant $\sqrt{-\breve{h}}$.
The fact that the string Hamiltonian~(\ref{ham1normp}) is invariant
with respect to changes in the normalization of the determinant $h$
confirms once again that the string Hamiltonian is conformally invariant.

The energy-momentum $T^{\alpha\beta}$ of the brane is defined to be
$2/\sqrt{-h}$ times the variation of the Lagrangian
with respect to the worldsheet metric,
\begin{equation}
  T^{\alpha\beta}
  \equiv
  \frac{2}{\sqrt{-h}}
  \frac{\partial \Lag}{\partial h_{\alpha\beta}}
  \ .
\end{equation}
Variation of the Lagrangian $\Lag = -T \sqrt{-h}$ gives
\begin{equation}
  \frac{2}{\sqrt{-h}}
  \delta \Lag
  =
  - 2 T
  \delta \ln \sqrt{-h}
  =
  - T
  h^{\alpha\beta} \delta h_{\alpha\beta}
  \ ,
\end{equation}
so the energy-momentum tensor is proportional to the worldsheet metric
with overall normalization equal to minus the tension $T$,
\begin{equation}
\label{Tbrane}
  T^{\alpha\beta}
  =
  -T h^{\alpha\beta}
  \ .
\end{equation}
The energy-momentum is covariantly conserved,
\begin{equation}
\label{DTbrane}
  D_\alpha T^{\alpha\beta}
  =
  -T D_\alpha h^{\alpha\beta}
  =
  0
  \ ,
\end{equation}
which holds because the metric is (by definition of the covariant derivative)
covariantly constant.

%The Hamiltonian equations of motion~(\ref{hamstring})
%remain valid in the limit $T \rightarrow 0$ of a tensionless brane.
%In that limit the momenta $P^\alpha{}_\mu$ remain finite,
%while the diverging worldsheet derivatives and Hamiltonian can be replaced by
%finite quantities
%\begin{equation}
%  \frac{\partial}{\partial \sigma^\alpha}
%  \rightarrow
%  T \frac{\partial}{\partial \sigma^\alpha}
%  \ , \quad
%  H
%  \rightarrow
%  T H
%  \ .
%\end{equation}

\end{appendices}

% for bibtex
%\bibliographystyle{unsrt}
\bibliography{bh}

%% for biber
%\printbibliography

\end{document}